\documentclass[12pt,draftcls,onecolumn]{IEEEtran}
\usepackage[caption=false, font=footnotesize]{subfig}
\usepackage[noadjust]{cite}
\usepackage{amsmath,amssymb,amsfonts}
\usepackage{algorithmic}
\usepackage{graphicx}
\usepackage{algorithm,algorithmic}
\usepackage{hyperref,xcolor}
\hypersetup{hidelinks=true}
\usepackage{textcomp}
\def\BibTeX{{\rm B\kern-.05em{\sc i\kern-.025em b}\kern-.08em
		T\kern-.1667em\lower.7ex\hbox{E}\kern-.125emX}}
\usepackage{balance}

\newtheorem{theorem}{Theorem}[section]
\newtheorem{lemma}{Lemma}[section]
\newtheorem{definition}{Definition}[section]
\newtheorem{assumption}{Assumption}[section]
\newtheorem{remark}{Remark}[section]

\allowdisplaybreaks
\begin{document}
	\title{Online Distributed Optimization With Limited Communication Data Rate, Part I:  Two-Parameter Asymptotic Zero-Error Encoding and Decoding}
	\author{
		Songquan Yao,~\IEEEmembership{}
		Siyu Xie,~\IEEEmembership{}
		and Tao Li,~\IEEEmembership{Senior Member, IEEE} %\\
		%University of Electronic Science and Technology of China, Chengdu 611731, China \\
		\thanks{This work was supported by Natural Science Foundation of China
			under Grant No. 62673473, and the Sichuan Science and Technology Program under Grant 2025ZNSFSC1511. Corresponding author: Tao Li.}
		\thanks{Songquan Yao is with the Institute of Systems Science, Academy of Mathematics and Systems Science, Chinese Academy of Sciences, Beijing 100190, China (e-mail: songquanyao@amss.ac.cn).}
		\thanks{Siyu Xie is with the School of Aeronautics and Astronautics, University of Electronic Science and Technology of China, Chengdu 611731, China (e-mail: syxie@uestc.edu.cn).}
		\thanks{Tao Li is with the Key Laboratory of Management, Decision and Information Systems, Institute of Systems Science, Academy of Mathematics and Systems Science, Chinese Academy of Sciences, Beijing 100190, China, and also with the School of Mathematical Sciences, University of Chinese Academy of Sciences, Beijing 100149, China (e-mail: litao@amss.ac.cn).}
	}

	\markboth{Journal of \LaTeX\ Class Files, DECEMBER~2026}{Shell \MakeLowercase{\textit{et al.}}: Bare Demo of IEEEtran.cls for IEEE Journals}
	
	\maketitle
	
	\begin{abstract}
		For distributed online optimization problems with limited communication data rates, we propose an algorithm using a two-parameter asymptotic zero-error quantization scheme. A differential encoding and decoding scheme is developed with a step size and a scaling function, which determine the update size and the reduction rate of the quantizer's dynamic range, respectively. We show that the quantizers remain unsaturated if the lower bounds of quantization levels are met. Accordingly, we show that one bit per scalar component suffices for both the decision and the auxiliary variables. By properly choosing the step sizes of the proposed algorithm, we establish an upper bound on the dynamic regret related to bits used for  communication, ensuring the algorithm can track the optimal solution of dynamically changing objective functions. Finally, a numerical simulation validates the theoretical findings and the practical effectiveness of the proposed algorithm.
	\end{abstract}
	
	
	\section{Introduction}
	\label{sec:introduction}
	
	\IEEEPARstart{O}{nline} distributed optimization has been widely studied for solving optimization problems in large-scale systems, such as online economic dispatch in smart grids (\cite{50}). In this problem, the total power demand changes over time, and the agents need to work together to track the optimal solution while satisfying their local time-varying constraints. By formulating the problem using a Lagrangian function, online distributed optimization provides a way to minimize the cumulative cost under these time-varying constraints.

	Online distributed optimization problems are categorized into unconstrained and constrained scenarios. Early research focused on unconstrained problems (\cite{5},\cite{6},\cite{8},\cite{44}), but more recent studies have turned to constrained settings because of their practical values. Existing literature in this domain can be divided based on the objectives and constraints addressed: Yao et al. (\cite{40}) and Li et al. (\cite{19}) studied dynamic regret, addressing generic constraint sets and coupled inequality constraints, respectively. Yan et al. (\cite{21}), Ma et al. (\cite{46}), and Eshraghi et al. (\cite{47}) developed different algorithms, including distributed gradient descent, ADMM, and dual averaging, for constrained online optimization and established sublinear static regret bounds.
	
	%Despite these advancements, a significant gap remains: all the aforementioned works rely on the assumption of ideal communication with infinite data rates. In practical systems, communication resources are strictly limited, and agents must operate under finite communication data rates. This limitation prevents agents from exchanging exact state information with their neighbors, thereby enhancing  the difficulty of tracking time-varying optimal solutions. Finite bandwidth not only complicates local decision-making processes but also degrades the overall convergence performance of the distributed algorithm. Given these challenges, there is a pressing need to transition from ideal communication models to more realistic, bandwidth-constrained frameworks to ensure the reliability of online distributed optimization in real-world applications.
	
	Since agents cannot share exact state information with their neighbors, some works investigated quantized communication, but assumed an infinite data rate. Yuan et al. (\cite{11}) and Zhang et al. (\cite{12}) developed probabilistic quantizers to achieve sublinear static and dynamic regret, respectively. Reisizadeh et al. (\cite{61}) used a random quantizer to achieve algorithm convergence. Chen et al. (\cite{62}) developed a dithered quantizer, and guaranteed the algorithm convergence. Similarly, Rikos et al. (\cite{49}) designed a quantized average gradient descent algorithm and ensured linear convergence.
	
	In the above works, an infinite data rate was assumed. In practice, however, bandwidth is limited, and agents can exchange only finite-rate messages. This constraint affects both local decision-making and the convergence of distributed optimization algorithms, and thus must be taken into account when designing practical schemes. Finite-bit quantizers were studied in both deterministic (\cite{10,14}) and adaptive (\cite{32}) settings, with the goal of achieving sublinear static regret or compressing signals. Zhou et al. (\cite{13}) proposed a limited-data-rate encoding-decoding scheme, but did not specify the quantization levels used.
	
	Existing literature on constrained online quantized distributed optimization has the following limitations:
	
	\begin{enumerate}
		\item Most existing works still require an infinite number of bits for encoding and decoding, and they fail to meet true communication bottlenecks.
		
		%\item Most state-of-the-art methods rely on balanced graphs, e.g., assuming doubly stochastic adjacency matrices. This assumption restricts their applicability to networks with equal in-and-out degrees. They failed to deal with networks with unequal in-and-out degrees, such as sensor network cooperative localization \cite{8}.
		
		\item Many finite-bit algorithms focus on static regret, and it is inadequate for online settings. When objective functions vary over time, dynamic regret serves as a more informative and essential metric to evaluate the algorithm's real-time tracking capability.
	\end{enumerate}
	
	%For the above limitations, this paper proposes a constrained online Push–Pull algorithm over unbalanced directed graphs, integrated with a novel two-parameter asymptotic zero-error encoding–decoding strategy. The algorithm coordinates local decision variables through weighted averaging and gradient-like updates, followed by projection onto local constraint sets. For accurate tracking, an auxiliary variable is introduced to track the global gradient direction. Distinct from conventional approaches (e.g., \cite{36}), our theoretical framework exploits the non-expansiveness of the projection operator and the smoothness and strong convexity of the loss functions. This proof technique directly minimizes the mathematical errors induced by the nonlinearity of the projection operator, yielding a more precise error bound. Notably, while standard analysis techniques from \cite{36} fail to analyze both the quantizers' unsaturation and the dynamic regret in this setting, our proposed method successfully resolves these analytical challenges.
	
	To address these limitations, we propose a constrained online Push-Pull algorithm, and a two-parameter asymptotic zero-error encoding-decoding strategy. The algorithm updates local decision variables by weighted averaging and gradient-like steps, then projects them onto local constraint sets. An auxiliary variable follows the global gradient direction to improve tracking. Unlike the approach in \cite{36}, our analysis uses the non-expansiveness of the projection operator, along with the smoothness and the strong convexity of the loss functions. This leads to a tighter error bound by reducing the errors caused by the nonlinearity of the projection operator. Standard techniques from \cite{36} can handle neither the quantizers' unsaturation problem of the proposed algorithm nor the corresponding dynamic regret, while our method handles both. Deterministic quantizers have wide applications in the real world, but there are still some situations where probabilistic quantizers perform better than their deterministic counterparts. For example, in image processing, deterministic quantizers map smooth gradients into steps. This can introduce visible color bands in the resulting images. In contrast, probabilistic quantizers convert harsh color bands into random noise imperceptible to the human eye, yielding more natural visual transitions. Probabilistic quantizers are investigated in the companion paper (\cite{72}).
	
	The main contributions of this paper are summarized as follows:
	
	\begin{enumerate}
		\item In contrast to the infinite-bit quantization schemes in \cite{11} and \cite{12}, we propose a novel finite-bit differential encoding-decoding strategy featuring asymptotic zero-error properties. We introduce a new perspective by embedding a gradient-descent-like prediction mechanism directly into the design of our encoding-decoding strategy, enabling the framework to dynamically anticipate and compensate for tracking deviations. We prove that by properly choosing the step sizes and the  scaling functions, the estimation error asymptotically converges to zero without triggering quantizers' saturation. This framework establishes a rigorous guarantee for accurate state-tracking under strict communication constraints, requiring only a finite number of bits.
		
		\item We establish an explicit lower bound on the number of quantization levels to guarantee that the quantizers remain unsaturated. We prove that by setting the quantization levels for the decision and auxiliary variables to a minimal threshold of $3$, the quantizers are unsaturated. %We demonstrate that when the lower bounds are met, the upper bound of the dynamic regret  is sublinear.
		
		\item We establish an explicit upper bound on the dynamic regret that is nonincreasing in the number of bits used for communication and show that the bound is sublinear.
		
		\item The proposed constrained Push–Pull algorithm is robust to the accumulated quantization errors, maintaining the ability to continuously track time-varying optimal solutions with limited communication data rate.
	\end{enumerate}
	
	The remainder of this paper is organized as follows. Section 2 introduces the online distributed optimization problem and the relevant knowledge. Section 3 presents the proposed encoding-decoding strategy and the online constrained Push-Pull algorithm based on this strategy. Section 4 provides a numerical simulation and the corresponding analysis. Section 5 concludes the paper and discusses future research directions.
	
	\textbf{Notations}: $\|\cdot\|:$ The 2-norm of the matrix; $\|\cdot\|_F:$ The $F$-norm of the matrix; $A^T:$ The transpose of matrix $A$; $\rho(A):$ The spectral radius of matrix $A$; $\mathbb{R}^n:$ $n$-dimensional real-valued vector space; $I:$ Identity matrix of some order; $\textbf{1}:$ Vector with all ones of some dimension; $\textbf{0}:$ Matrix with all zeros of some dimension; $\mathcal{P}_\mathcal{X}(\cdot):$ Projection on constraint set $\mathcal{X}$; $\mathbb{Z}^{+}:$ Set of positive integers.
	
	\section{Problem formulation}
	
	Consider a network of $N$ agents, where each agent is capable of local data collection, processing, and localized information exchange. The objective of this network is to cooperatively solve the following constrained time-varying optimization problem:
	\begin{equation}\label{q}
		\min_{x\in \mathcal{X}}f_t(x)=\sum_{i=1}^Nf_{i,t}(x),
	\end{equation}
	where $t=1,...,T$, $\mathcal{X}\subseteq \mathbb{R}^m$ is the constraint set of problem (\ref{q}), and $f_{i,t}$ is the local loss function of node $i$ at time step $t$. Denote $x_{t}^*=\arg\min_{x\in \mathcal{X}}f_{t}(x)$ as the minimizer at time step $t$.
	
	%使用有向连通图$G=\{V,E,A\}$来描述该通信网络，其中$V=\{1,2,...,N\}$是网络顶点组成的集合，$E$是网络的边缘组成的集合，$E$中的元素用二元组$(i,j)$表示，$(i,j)\in E$意味着节点$j$能够从节点$i$处接收信息，其中$i,j\in V$. 记$N_i^{in}=\{j|(j,i)\in E\}$为节点$i$的父节点构成的集合，$N_i^{out}=\{j|(i,j)\in E\}$为节点$i$的子节点构成的集合，$A=(a_{ij})_{N\times N}$称为图$G$的加权邻接矩阵。当网络中任意两个不同的节点之间均存在一条有向的通信路径时，那么这个有向图是强连通图。
	The communication network is modeled as a directed graph $\mathcal{G}=\{\mathcal{V}, \mathcal{E}, \mathcal{A}\}$, where $\mathcal{V}=\{1, 2, \dots, N\}$ represents the set of nodes and $\mathcal{E} \subseteq \mathcal{V} \times \mathcal{V}$ is the set of edges. $(i, j) \in \mathcal{E}$ implies that node $j$ can receive information from node $i$. Accordingly, the sets of in-neighbors and out-neighbors of node $i$ are denoted by $\mathcal{N}_i^{\text{in}} = \{j \mid (j, i) \in \mathcal{E}\}$ and $\mathcal{N}_i^{\text{out}} = \{j \mid (i, j) \in \mathcal{E}\}$, respectively. The weighted adjacency matrix associated with $\mathcal{G}$ is defined as $\mathcal{A} = [a_{ij}] \in \mathbb{R}^{N \times N}$, where $a_{ij} > 0$ if $(j, i) \in \mathcal{E}$ and $a_{ij} = 0$ otherwise. A matrix $M = [m_{ij}] \in \mathbb{R}^{N \times N}$ is column-stochastic if $\mathbf{1}^T M = \mathbf{1}^T$, and row-stochastic if $M \mathbf{1} = \mathbf{1}$, where $\mathbf{1}$ denotes the $N$-dimensional all-ones vector. The graph induced by $M$ is denoted as $\mathcal{G}_M = (\mathcal{V}, \mathcal{E}_M)$, where $(j, i) \in \mathcal{E}_M$ if and only if $m_{ij} > 0$. A directed graph is strongly connected if there exists a directed path between any pair of distinct nodes. Furthermore, $\mathcal{G}_M$ is balanced if $\sum_{j=1}^N m_{ij} = \sum_{j=1}^N m_{ji}$ for all $i \in \mathcal{V}$; otherwise, it is unbalanced. At each time step $t$, node $i$ only has access to its local loss function $f_{i,t}$.
	
	For problem \eqref{q}, nodes must exchange information over the network $\mathcal{G}$. Specifically, each node leverages its local historical data and the information received from its in-neighbors to generate a local prediction $x_{i,t+1}$ for the next optimal decision $x_{t+1}^*$, subsequently incurring a local cost $f_{i,t+1}(x_{i,t+1})$. The tracking performance of this online algorithmic framework is evaluated via dynamic regret.
	
	\begin{definition}(\cite{2})
		Let $\{x_{i,t},t=1,2,\cdots,T,i=1,2,\cdots,N\}$ denote the sequence of local decisions of an online distributed optimization algorithm. Dynamic regret is defined as $R_T^D=\sum_{i=1}^N\sum_{t=1}^T (f_t(x_{i,t})-f_t(x_t^*))$, where $x_t^*=\arg\min_{x\in\mathcal{X}} f_t(x)$, and $T$ is the time horizon.
	\end{definition}
	
	To establish the main theoretical results for optimization problem \eqref{q}, the following standard assumptions are imposed on the constraint set and the loss functions.
	
	\begin{assumption}\label{B1}
		The constraint set $\mathcal{X} \subset \mathbb{R}^d$ is a compact, closed, and bounded set. Specifically, there exists a positive constant $D$ such that $\|x\| \leq D$ for all $x \in \mathcal{X}$.
	\end{assumption}
	
	\begin{assumption}\label{B2}
		There exists a positive constant $M$ such that $\|\nabla f_{i,t}(x)\| \leq M$ holds for all $t \in \mathbb{Z}^{+}$, $i \in \{1, 2, \dots, N\}$, where $x \in \mathcal{X}$.
	\end{assumption}
	
	\begin{assumption}\label{AS1}
		For each $t \in \{1, \dots, T\}$ and $i \in \{1, \dots, N\}$, the local loss function $f_{i,t}(x)$ is continuously differentiable and $L$-smooth on $\mathcal{X}$, i.e., there exists a constant $L > 0$ such that
		\begin{align}\label{LC}
			\|\nabla f_{i,t}(x) - \nabla f_{i,t}(y)\| \leq L\|x - y\|, \quad \forall x, y \in \mathcal{X}.
		\end{align}
	\end{assumption}
	
	\begin{assumption}\label{AS2}
		The global objective function $f_{t}(x) = \sum_{i=1}^N f_{i,t}(x)$ is $\mu$-strongly convex for each $t \in \{1, \dots, T\}$, i.e., there exists a constant $\mu > 0$ such that for any $x, y \in \mathcal{X}$,
		\begin{align}\label{Sconvex}
			f_{t}(y) - f_{t}(x) \geq \nabla f_{t}(x)^T (y - x) + \frac{\mu}{2}\|x - y\|^2.
		\end{align}
	\end{assumption}
	
	%\begin{assumption}\label{AS4}
	%	The temporal variations of the optimal solution and the global gradient profile satisfy the following asymptotic conditions: \textcolor{red}{$\|x_{t+1}^* -x_t^*\|$, $\|\nabla f_t(x_t^*)\|$, and $\sup_{x \in \mathcal{X}^N} \|\nabla F_{t+1}(x) - \nabla F_t(x)\|$ are bounded. }
	
	%\end{assumption}
	\begin{remark}
		Assumptions \ref{B1}--\ref{AS2} are widely adopted in the literature on constrained online distributed optimization (see, e.g., \cite{18}, \cite{19}).
	\end{remark}
	
	\section{Algorithm design}
	
	In this section, we present the algorithmic framework and the corresponding tracking mechanisms. To clearly understand the design paradigm, we first introduce the iterative process of the online constrained distributed optimization algorithm under an ideal communication scenario. For each node $i \in \mathcal{V}$ at time step $t$, the update equations for the states $x_{i,t}$ and $y_{i,t}$ are given by
	\begin{align}
		y_{i,t+1} =& (1-\alpha_2)y_{i,t} + \alpha_2\sum_{j=1}^N c_{ij}\hat{y}_{j,t} + \nabla f_{i,t}(x_{i,t}), \label{algorithm3} \\
		x_{i,t+1} =& \mathcal{P}_{\mathcal{X}} \Bigg[ (1-\beta)x_{i,t} + \beta \sum_{j=1}^N r_{ij}\hat{x}_{j,t} - \alpha_1(y_{i,t+1}- y_{i,t}) \Bigg], \label{algorithm4}
	\end{align}
	where $\alpha_1 > 0$ and $\alpha_2, \beta \in (0,1)$ denote the algorithm step sizes, $y_{i,1}=\textbf{0}$, and $c_{ij}, r_{ij} \geq 0$ are the network weight coefficients for $i,j \in \{1, 2, \dots, N\}$. The variables $\hat{x}_{i,t}$ and $\hat{y}_{i,t}$ represent the continuous-valued internal estimates of the decision and auxiliary states, respectively, which are updated via the following linear differential prediction rules:
	\begin{align}
		\hat{x}_{j,t} &= x_{j,t} + h_1(\hat{x}_{j,t-1} - x_{j,t-1}), \label{1} \\
		\hat{y}_{j,t} &= y_{j,t} + h_2(\hat{y}_{j,t-1} - y_{j,t-1}), \label{2}
	\end{align}
	where $h_1, h_2 \in (-1,1)$ are tuning parameters of the prediction strategy. Mathematically, the tracking error dynamics in \eqref{1} and \eqref{2} can be interpreted as a gradient-descent-like recursion with respect to the estimation error $\hat{x}_{j,t} - x_{j,t}$, guaranteeing that $\lim_{t \to \infty} (\hat{x}_{j,t} - x_{j,t}) = \textbf{0}$. This asymptotic property under ideal  communication provides the foundational insights for our subsequent finite-bit encoding-decoding strategy.
	
	Building upon this prediction mechanism, we further design a two-parameter differential encoding-decoding strategy tailored for bandwidth-constrained environments. We consider a realistic network where nodes cannot exchange exact states and are restricted to error-free and  finite-bit digital channels. Each directional channel is equipped with an encoder-decoder pair. Specifically, the uniform quantizer $Q_{K_x}: \mathbb{R}^d \to \mathbb{R}^d$ with $K_x$ quantization levels is defined element-wise for any vector $x = [x_1, \dots, x_d]^T$ as $Q_{K_x}(x) = [q_{K_x}(x_1), \dots, q_{K_x}(x_d)]^T$, where the scalar quantizer $q_{K_x}: \mathbb{R} \to \mathbb{R}$ is given by:
	\begin{equation}\label{qkx}
		q_{K_x}(x)=
		\begin{cases}
			K_x & x>K_x+\frac{1}{2},\\
			i & i-\frac{1}{2}<x\leq i+\frac{1}{2}, i=-K_x,\\
			&-K_x+1,\cdots,K_x-1,K_x,\\
			-K_x & x<-K_x-\frac{1}{2}.
		\end{cases}
	\end{equation}
	The internal state and symbolic output of the encoder $\Phi_j$ at node $j$ are sequentially generated via:
	\begin{align}
		r_{j,t} &= Q_{K_x}\left( \frac{1}{\beta_{1,t}} \big( x_{j,t} - x_{j,t-1} - h_1(\hat{x}_{j,t-1} - x_{j,t-1}) \big) \right), \label{5} \\
		\hat{x}_{j,t} &= \beta_{1,t}r_{j,t} + \hat{x}_{j,t-1}. \label{3}
	\end{align}
	The initial state is set to $\hat{x}_{j,1} = \textbf{0}$, and $r_{j,t}$ is then transmitted to the out-neighbors of node $j$. The term ``two-parameter'' in this scheme highlights the joint coupling between the static prediction gain $h_1>0$ and the time-varying scaling function $\beta_{1,t} > 0$, which dynamically regulate the magnitude of the quantizer input
	to prevent saturation.
	
	\begin{remark}
		The uniform quantizer $Q_{K_x}$ is unsaturated if the input vector satisfies $\|x\|_\infty \leq K_x + \frac{1}{2}$, which yields a bounded quantization error of $\|Q_{K_x}(x) - x\|_\infty \leq \frac{1}{2}$. Otherwise, the quantizer enters the saturation region. A similar property holds for $Q_{K_y}$ with respect to the threshold $K_y + \frac{1}{2}$. Once saturation occurs, the quantizer acts as a hard clipping operator, forcing the encoded outputs to discard significant state information. This severe distortion breaks the error-bounding properties of the differential encoding and decoding scheme, causing the recursive estimation dynamics to fail and leading to the divergence of the tracking errors.
	\end{remark}
	
	For each directed communication channel $(j,i) \in \mathcal{E}$, the $i$-th agent receives the encoded codeword $r_{j,t}$ and uses the local decoder $\Psi_{ji}$ to reconstruct the decision state $x_{j,t}$ via:
	\begin{align}
		\hat{x}_{ji,t} = \beta_{1,t}r_{j,t} + \hat{x}_{ji,t-1}, \label{4}
	\end{align}
	where $\hat{x}_{ji,1} = \textbf{0}$, and $\hat{x}_{ji,t}$ denotes the decoded estimate of the receiver side. %Here, the time-varying scaling function $\beta_{1,t}$ ensures that the estimation error asymptotically vanishes under finite-bit quantization constraints.
	
	Symmetrically, the auxiliary variable $y_{j,t}$ undergoes an identical two-parameter asymptotic zero-error encoding-decoding procedure. The internal state updates of the encoder and the symbolic output for the auxiliary variable are given by:
	\begin{align}
		s_{j,t} &= Q_{K_y} \left( \frac{1}{\beta_{2,t}} \big( y_{j,t} - y_{j,t-1} - h_2(\hat{y}_{j,t-1} - y_{j,t-1}) \big) \right), \label{6} \\
		\hat{y}_{j,t} &= \beta_{2,t}s_{j,t} + \hat{y}_{j,t-1}, \label{7}
	\end{align}
	where $\hat{y}_{j,1} = \textbf{0}$, and $Q_{K_y}$ represents a uniform quantizer with $K_y$ quantization levels. The mathematical formulation of $Q_{K_y}$ is obtained by parameterizing the definition of $Q_{K_x}$ in \eqref{qkx} with $K_y$ instead of $K_x$. Correspondingly, upon receiving the codeword $s_{j,t}$ over channel $(j,i) \in \mathcal{E}$, the $i$-th agent reconstructs the auxiliary state through the decoder $\Psi_{ji}$ as follows:
	\begin{align}
		\hat{y}_{ji,t} = \beta_{2,t}s_{j,t} + \hat{y}_{ji,t-1}, \label{8}
	\end{align}
	where $\hat{y}_{ji,1} = \textbf{0}$, and $\hat{y}_{ji,t}$ is the final output of the decoder.
	
	%\begin{remark}
	%	Equation (\ref{3}) shares the same design principle as equation (\ref{1}). However, since equation (\ref{3}) is an encoding–decoding strategy designed for the finite-bit quantized communication scenario where communication is constrained, its unsaturation property must be analyzed. If it can be shown that at each time instant, the uniform quantizer involved in (\ref{3}) is unsaturated, and if the tuning variable $\beta_{1,t}$ in (\ref{3}) is properly designed, then by the analysis method of the gradient descent algorithm, it can also be concluded that $\hat{x}_{j,t}$ in this equation is a variable that can effectively track $x_{j,t}$. Consequently, Equation (\ref{3}) also constitutes a valid encoding–decoding strategy.
	%\end{remark}
	
	Based on the aforementioned two-parameter differential encoding and decoding architecture, we formally present the complete framework of our algorithm. Specifically, for each node $i \in \mathcal{V}$ at time step $t$, the state trajectories evolve according to the following  Push--Pull iterative equations with limited communication data rate:
	\begin{align}
		y_{i,t+1} =& (1-\alpha_2)y_{i,t} + \alpha_2\sum_{j=1}^N c_{ij}\hat{y}_{ji,t} + \nabla f_{i,t}(x_{i,t}), \label{algorithm1} \\
		x_{i,t+1} =& \mathcal{P}_{\mathcal{X}} \Bigg[ (1-\beta)x_{i,t} + \beta \sum_{j=1}^N r_{ij}\hat{x}_{ji,t} - \alpha_1(y_{i,t+1}- y_{i,t}) \Bigg]. \label{algorithm2}
	\end{align}
	
	Combining the recursive definitions in \eqref{3} and \eqref{4} with the identical initial conditions $\hat{x}_{ji,1} = \hat{x}_{j,1} = \textbf{0}$, it follows immediately that the internal state of the encoder matches the decoded estimate of the receiver side, i.e., $\hat{x}_{ji,t} = \hat{x}_{j,t}$ holds for all $t \geq 1$, $j \in \mathcal{V}$, and $i \in \mathcal{N}_j^{\text{out}}$.
	
	For the subsequent analysis of quantizer unsaturation and dynamic regret bounds, this section introduces the compact formulation of the proposed algorithmic framework. By stacking the local variables of all nodes, the global dynamics can be expressed as follows:
	\begin{align}
		y_{t+1} &= (1-\alpha_2)y_{t} + \alpha_2 C \hat{y}_{t} + \nabla F_{t}(x_{t}), \label{yt} \\
		x_{t+1} &= \mathcal{P}_{\mathcal{X}^N} \left[ (1-\beta)x_{t} + \beta R \hat{x}_{t} - \alpha_1(y_{t+1} - y_{t}) \right], \label{xt}
	\end{align}
	where \begin{align*}
		x_t&=[x_{1,t},x_{2,t},\cdots,x_{N,t}]^{T}\in \mathbb{R}^{N\times m},\notag\\
		y_t&=[y_{1,t},y_{2,t},\cdots,y_{N,t}]^{T}\in \mathbb{R}^{N\times m},\\
		\hat{x}_t&=[\hat{x}_{1,t},\hat{x}_{2,t},\cdots,\hat{x}_{N,t}]^{T}\in \mathbb{R}^{N\times m},\notag\\
		\hat{y}_t&=[\hat{y}_{1,t},\hat{y}_{2,t},\cdots,\hat{y}_{N,t}]^{T}\in \mathbb{R}^{N\times m},\\
		\mathcal{P}_{\mathcal{X}^N}(z_t)&=[\mathcal{P}_{\mathcal{X}}(z_{1,t}),\cdots,\mathcal{P}_{\mathcal{X}}(z_{N,t})]^{T}\in \mathbb{R}^{N\times m},\\
		z_t&=[z_{1,t},\cdots,z_{N,t}]^{T}\in \mathbb{R}^{N\times m},\\
		\nabla F_t(x_t)&=[\nabla f_{1,t}(x_{1,t}),\cdots,\nabla f_{N,t}(x_{N,t})]^T,
	\end{align*}
	and $\mathcal{X}^N = \prod_{i=1}^N \mathcal{X}$ denotes the $N$-fold Cartesian product of the local constraint set $\mathcal{X}$.
	
	For the stability and convergence of the compact  dynamics, the following assumption is imposed on the weight matrices $C = [c_{ij}] \in \mathbb{R}^{N \times N}$ and $R = [r_{ij}] \in \mathbb{R}^{N \times N}$.
	
	\begin{assumption}\label{AS3}
		The communication graphs $\mathcal{G}_R$ and $\mathcal{G}_C$ induced by the weight matrices $R$ and $C$ are both strongly connected. Furthermore, $R$ is a row-stochastic matrix and $C$ is a column-stochastic matrix.
	\end{assumption}
	
	In the Push-Pull design paradigm, the weight matrix $R$ governs the consensus protocol for the decision variable $x_{i,t}$ over the directed edges of $\mathcal{G}_R$, while $C$ regulates the tracking and estimation protocol for the auxiliary variable $y_{i,t}$ over the directed graph $\mathcal{G}_C$.
	
	%\begin{remark}
	%通信网络$G$在通信中耗费的总比特数为$$\sum_{t=1}^T \sum_{i=1}^N\Bigg(\lceil{\log_2(\lceil \frac{4K_1+2}{h_t^{(1)}}\rceil+1)}\rceil+\lceil{\log_2(\lceil \frac{4K_2+2}{h_t^{(2)}}\rceil+1)}\rceil\Bigg).$$
	%\end{remark}
	
	\section{Main result}
	
	In this section, we establish the theoretical guarantees for the proposed algorithm. We begin by deriving an explicit lower bound on the quantization levels to prevent the quantizers from entering the saturation region. Building upon this unsaturation guarantee, we prove that the proposed algorithm achieves a sublinear dynamic regret bound. Furthermore, we demonstrate that the proposed algorithm sustains its sublinear tracking performance even under an extremely coarse quantization policy, specifically when the quantization levels for the decision and the auxiliary variables are both restricted to a minimal of $3$. To facilitate the subsequent analytical derivations of quantizer unsaturation and the upper bound of the dynamic regret, an important lemma is provided below.
	
	\subsection{Algorithm parameter design}
	To facilitate the analysis of the quantizers' unsaturation properties and the global dynamic regret, we first establish an essential lemma. Let $\overline{x}_t := u^T x_t \in \mathbb{R}^{1 \times m}$, $z_{i,t} := y_{i,t} - y_{i,t-1}$, and $z_t = [z_{1,t}, z_{2,t}, \dots, z_{N,t}]^T \in \mathbb{R}^{N \times m}$.
	
	Due to the coupling between the dynamics of $x_t$ and the updates of $y_t$, compounded by the nonlinear distortions from finite-bit quantization, establishing an explicit parameter range to consistently avoid the quantizers' saturation poses a prominent challenge.
	
	In the following, we establish the explicit bit-rate requirements to guarantee that the quantizers $Q_{K_x}$ and $Q_{K_y}$ remain unsaturated, along with the corresponding sufficient conditions.
	
	Let $F=6\sqrt{N}(\|R-I\|\Lambda\sqrt{N}(NM/b+4M\|C-I\|\Lambda/(ab))+(N+\Lambda/\gamma)M+2M+4M\Lambda\|C-I\|/a)$, where $a$, $b$, $\Lambda$, and $\gamma$ are defined in Lemma \ref{lemma52}.
	\begin{lemma}\label{theorem1}
		Suppose that Assumptions \ref{B1}-\ref{B2}, \ref{AS3}, and conditions in Lemma \ref{lemma52} hold. If $h_1, h_2\in (0,1]$,  $\|x_{i,1}\|_\infty\leq \frac{1}{2D_4\sqrt{h_1}}$, $\alpha_2m_1\leq \beta\leq  \alpha_2m_2$, $\gamma\in (\max\{\rho((1-\alpha_2)I+\alpha_2C-v\textbf{1}^T), \rho((1-\beta)I+\beta R-\textbf{1}u^T)\},\min\{1-a\alpha_2, 1-b\beta\})$, where $a$, $b$, $m_1$, and $m_2$ are defined in Lemma \ref{lemma52}, $D_4\geq (N+1+h_1)D+D_1M$, and $0<D_1\leq 1/F$, then for any given quantization levels $K_x \geq 1$ and $K_y\geq 1$, the parameter feasible sets $\Omega_K$, $\Omega_{K_x}$, $\Omega_{K_y}$, and $\Omega_{K_x}\cap\Omega_{K_y}$ are guaranteed to be non-empty, where $\Omega_{K_x}$, $\Omega_{K_y}$, and $\Omega_K$ are defined below.
		
		\begin{align}
			\Omega_{K_x}=&\Bigg\{(\alpha_1,\alpha_2,\beta,h_1,h_2)|\; \alpha_1=D_1\beta_{1,T}, 0<D_1\leq \frac{1}{F},  M_1(\beta,\alpha_2,h_1,h_2)<K_x+\frac{1}{2}\Bigg\},\label{theorem112}
		\end{align}
		\begin{align}
			\Omega_{K_y}=&\Bigg\{(\alpha_1,\alpha_2,\beta,h_1,h_2)|\; M_2(\alpha_2)<K_y+\frac{1}{2}\Bigg\},\label{theorem113}
		\end{align}
	    and
	    \begin{align}
	    	&\Omega_K\notag\\
	    	=&\Bigg\{(\beta_{1,t},\beta_{2,t})|\; \beta_{1,t} = D_4/\sqrt{t}, D_4\geq (N+1+h_1)D+D_1M, 0<D_1\leq \frac{1}{F},\notag\\ &\beta_{2,t}=D_2\geq 6(N+\Lambda)M+12M+24M\Lambda\|C-I\|/a, \forall t \geq 1\Bigg\},\label{theorem114}
	    \end{align}
		where the auxiliary upper-bound envelopes $M_1(\beta, \alpha_2, h_1, h_2)$ and $M_2(\alpha_2)$ are structured as:
		\begin{align}
			&M_1(\beta, \alpha_2, h_1, h_2)\notag\\
			=&\sqrt{N}\Bigg(\|R-I\|\Bigg(\frac{\Lambda D\sqrt{\beta}}{2\sqrt{b}D_4}+\beta\Lambda\|R\|\sqrt{N}N\Bigg(2\max\nolimits_{i=1}^N\|x_{i,1}\|_\infty/b+\frac{2}{h_1b}\Bigg)\Bigg)+\|R-I\|\Lambda D_1\sqrt{N}\notag\\
			&\times\Bigg(\beta\Bigg(\frac{N}{1-\gamma}+\Lambda\Bigg)M+(1-\alpha_2+\alpha_2\|C\|)D_2\beta/a+\beta\Lambda\|C-I\|\|C\|(1+1/\gamma)\frac{2D_2}{a^2h_2}\notag\\
			&+4M\|C-I\|\Lambda/(ab)\Bigg)+D_1\Bigg((N+\Lambda/\gamma)M+\alpha_2(1-\alpha_2+\alpha_2\|C\|)D_2+\Lambda \alpha_2\|C-I\|\|C\|\notag\\
			&\times\frac{D_2}{a h_2}+4M\Lambda\|C-I\|/a\Bigg)+\beta\|R\|\Bigg(\max\nolimits_{i=1}^N\|x_{i,1}\|_\infty/(2\sqrt{h_1}D_4)+\frac{1}{h_1}\Bigg)\Bigg)\notag\\
			&+h_1\Bigg(\max\nolimits_{i=1}^N\|x_{i,1}\|_\infty/(2D_4\sqrt{h_1})+\frac{1}{h_1}\Bigg),
		\end{align}
		and
		\begin{align}
			M_2(\alpha_2)= 7/6+2\alpha_2\|C-I\|\Lambda \|C\|/a.
		\end{align}
	Besides, we have
	\begin{align}
		&\|x_{i,t+1}-x_{i,t}\|_\infty\notag\\
		\leq& \sqrt{N}\Bigg(\|R-I\|\Bigg(\frac{\Lambda D\sqrt{\beta}}{2\sqrt{b}D_4}+\beta\Lambda\|R\|\sqrt{N}N\Bigg(2\max\nolimits_{i=1}^N\|x_{i,1}\|_\infty/b+\frac{2}{h_1b}\Bigg)\Bigg)+\|R-I\|\Lambda D_1\sqrt{N}\notag\\
		&\times\Bigg(\beta\Bigg(\frac{N}{1-\gamma}+\Lambda\Bigg)M+(2M+\alpha_2\|C\|D_2)/a+(1-\alpha_2+\alpha_2\|C\|)D_2\beta/a\notag\\
		&+\beta\Lambda\|C-I\|\|C\|(1+1/\gamma)\frac{2D_2}{a^2h_2}+4M\|C-I\|\Lambda/(ab)\Bigg)+D_1\Bigg((N+\Lambda/\gamma)M+2M\notag\\
		&+\alpha_2\|C\|D_2+\alpha_2(1-\alpha_2+\alpha_2\|C\|)D_2+\Lambda \alpha_2\|C-I\|\|C\|\notag\\
		&\times\frac{D_2}{a h_2}+4M\Lambda\|C-I\|/a\Bigg)+\beta\|R\|\Bigg(\max\nolimits_{i=1}^N\|x_{i,1}\|_\infty/(2D_4\sqrt{h_1})+\frac{1}{h_1}\Bigg)\Bigg)\beta_{1,t},
	\end{align}
    and
    \begin{align}
    	&\|y_{i,t+1}-y_{i,t}\|_\infty\notag\\
    	\leq& (1/6+\alpha_2(2\|C-I\|\Lambda \|C\|/a+1-\alpha_2+\alpha_2\|C\|+\|C\|))\beta_{2,t}.
    \end{align}
\end{lemma}
	\begin{IEEEproof}
		We use mathematical induction to prove this lemma. When $l=1$, according to $F\geq 6M$, (\ref{yt})-(\ref{xt}), $D_2\geq M$, Assumption \ref{B2}, $\beta_{1,1}=D_4\geq (N+1+h_1)D+D_1M$,  $\hat{x}_{i,1}=\textbf{0}$, and $y_{i,1}=\hat{y}_{i,1}=\textbf{0}$, we have
		\begin{align}
			\|(y_{i,l+1}-y_{i,l}-h_2(\hat{y}_{i,l}-y_{i,l}))/\beta_{2,l}\|&\leq \|\nabla f_{i,1}(x_{i,1})\|/D_2\notag\\
			&\leq 1,\label{lemma62}
		\end{align}
		and
		\begin{align}
			&\|(x_{i,l+1}-x_{i,l}-h_1(\hat{x}_{i,l}-x_{i,l}))/\beta_{1,l}\|\notag\\
			\leq& \Bigg(\beta\sum_{j=1}^N\|x_{j,1}-\hat{x}_{j,1}\|+\beta\|x_{i,1}\|+\alpha_1\|\nabla f_{i,1}(x_{i,1})\|+h_1\|x_{i,1}\|\Bigg)/\beta_{1,1}\notag\\
			\leq& 7/6,\label{lemma61}
		\end{align}
		thus, according to (\ref{lemma62}) and  (\ref{lemma61}), we know that when $l=1$, the quantizers are unsaturated. In the following, we need to prove that if $l=2,3,\cdots,t-1$, we have $\|e_{x_i}(l)\|_\infty\leq \frac{1}{2}$ and $\|e_{y_i}(l)\|_\infty\leq \frac{1}{2}$, then we have $\|e_{x_i}(t)\|_\infty\leq \frac{1}{2}$ and $\|e_{y_i}(t)\|_\infty\leq \frac{1}{2}$, where $e_{x_i}(l)=Q_{K_x}((x_{i,l+1}-x_{i,l}-h_1(\hat{x}_{i,l}-x_{i,l}))/\beta_{1,l})-(x_{i,l+1}-x_{i,l}-h_1(\hat{x}_{i,l}-x_{i,l}))/\beta_{1,l}$ and  $e_{y_i}(l)=Q_{K_y}((y_{i,l+1}-y_{i,l}-h_2(\hat{y}_{i,l}-y_{i,l}))/\beta_{2,l})-(y_{i,l+1}-y_{i,l}-h_2(\hat{y}_{i,l}-y_{i,l}))/\beta_{2,l}$. When $\max_{l=1}^{t-1}\|e_{x_i}(l)\|_\infty\leq \frac{1}{2}$ and $\max_{l=1}^{t-1}\|e_{y_i}(l)\|_\infty\leq \frac{1}{2}$, we have
		\begin{align}
			\|\hat{x}_{i,l+1}-x_{i,l+1}\|_\infty&\leq |1-h_1|\|\hat{x}_{i,l}-x_{i,l}\|_\infty+\frac{1}{2}\beta_{1,l}, \notag\\
			&l=1, \cdots, t-1,\label{lemma63}
		\end{align}
		and
		\begin{align}
			\|\hat{y}_{i,l+1}-y_{i,l+1}\|_\infty&\leq |1-h_2|\|\hat{y}_{i,l}-y_{i,l}\|_\infty+\frac{1}{2}\beta_{2,l}, \notag\\
			&l=1, \cdots, t-1,\label{lemma64}
		\end{align}
		since $\beta_{1,t}=D_4/\sqrt{t}$ and $\beta_{2,t}=D_2$, from (\ref{lemma63}) and (\ref{lemma64}), we know that
		\begin{align}
			&\|\hat{x}_{i,l+1}-x_{i,l+1}\|_\infty\notag\\
			\leq& |1-h_1|^{l}\|\hat{x}_{i,1}-x_{i,1}\|_\infty+\frac{1}{2}\sum_{u=1}^l|1-h_1|^{l-u}\frac{D_4}{\sqrt{u}}\notag\\
			\leq& |1-h_1|^{l}\|\hat{x}_{i,1}-x_{i,1}\|_\infty+\frac{1}{2l}\sum_{u=1}^l |1-h_1|^{l-u}\sum_{u=1}^l \frac{D_4}{\sqrt{u}}\notag\\
			\leq& |1-h_1|^{l}\|x_{i,1}\|_\infty+\frac{\beta_{1,l}}{1-|1-h_1|}, l=1, \cdots, t-1,\label{lemma65}
		\end{align}
		and
		\begin{align}
			&\|\hat{y}_{i,l+1}-y_{i,l+1}\|_\infty\notag\\
			\leq& |1-h_2|^{l}\|\hat{y}_{i,1}-y_{i,1}\|_\infty+\frac{1}{2}\sum_{u=1}^l|1-h_2|^{l-u}\beta_{2,u}\notag\\
			\leq& \frac{\beta_{2,l+1}}{2(1-|1-h_2|)}, l=1, \cdots, t-1.\label{lemma66}
		\end{align}
		Similarly, we have $\sum_{l=1}^t \gamma^{t+1-l} \beta_{1,l}\leq \frac{2\beta_{1,t}}{1-\gamma}$. From Lemma \ref{lemma52}, $\gamma\in (\max\{\rho((1-\alpha_2)I+\alpha_2C-v\textbf{1}^T), \rho((1-\beta)I+\beta R-\textbf{1}u^T)\},\min\{1-a\alpha_2, 1-b\beta\})$, Lemma \ref{lemmaA2},  $\alpha_1=D_1\beta_{1,T}$, $\beta_{2,t}=D_2$, $\beta_{1,t}=D_4/\sqrt{t}$, $\sup_{t\geq 1}\sqrt{t}(1-h_1)^t\leq \frac{1}{2\sqrt{h_1}}$, and $\sup_{t\geq 1}\sqrt{t}(1-b\beta)^t\leq \frac{1}{2\sqrt{b\beta}}$, we have
		\begin{align}
			&\|x_{i,t+1}-x_{i,t}\|_\infty/\beta_{1,t}\notag\\
			\leq& \sqrt{N}(\beta\|R-I\|\|x_t-\textbf{1}\overline{x}_t\|+\beta\|R\|\|\hat{x}_t-x_t\|+\alpha_1\|z_{t}\|)\notag\\
			\leq& \sqrt{N}\Bigg(\beta\|R-I\|\Bigg(\Lambda D\gamma^t+\Lambda\beta\sqrt{N}\|R\|\sum_{l=1}^t \gamma^{t+1-l}N\Bigg(|1-h_1|^l\max\nolimits_{i=1}^N\|x_{i,1}\|_\infty+\frac{\beta_{1,l}}{1-|1-h_1|}\Bigg)\notag\\
			&+\Lambda\alpha_1\sqrt{N}\sum_{l=1}^t \gamma^{t+1-l}\Bigg((N+\Lambda\gamma^{l-1})\|z_2\|+2M+\alpha_2\|C\|D_2+\alpha_2((1-\alpha_2)+\alpha_2\|C\|)D_2\notag\\
			&+\alpha_2\Lambda\|C-I\|\sum_{u=2}^{l+1} \alpha_2\|C\|\frac{\beta_{2,u+1}}{2(1-|1-h_2|)}\gamma^{l-u}+4M\alpha_2\Lambda/(1-\gamma)\Bigg)\Bigg)\notag\\
			&+\alpha_1((N+\Lambda\gamma^{t-1})\|z_2\|+2M+\alpha_2\|C\|D_2+\alpha_2((1-\alpha_2)+\alpha_2\|C\|)D_2\notag\\
			&+\alpha_2\|C-I\|\Lambda\sum_{l=2}^{t+1} \alpha_2\|C\|\frac{\beta_{2,l}}{2(1-|1-h_2|)}\notag\\
			&\times\gamma^{t-l}+4M\alpha_2\|C-I\|\Lambda/(1-\gamma))+\beta\|R\|\Bigg(|1-h_1|^t\max\nolimits_{i=1}^N\|x_{i,1}\|_\infty+\frac{\beta_{1,t}}{1-|1-h_1|}\Bigg)\Bigg)/\beta_{1,t}\notag\\
			\leq& \sqrt{N}\Bigg(\|R-I\|\Bigg(\frac{\Lambda D\sqrt{\beta}}{2\sqrt{b}D_4}+\Lambda\beta^2\|R\|\sqrt{N}N\Bigg(\max\nolimits_{i=1}^N\|x_{i,1}\|_\infty/(1-\gamma)\notag\\
			&+\frac{2}{(1-|1-h_1|)(1-\gamma)}\Bigg)\Bigg)+\beta\|R-I\|\Lambda D_1\sqrt{N}\notag\\
			&\times\Bigg((\frac{N}{1-\gamma}+\alpha_2\Lambda)M+(2M+\alpha_2\|C\|D_2)/(1-\gamma)+(1-\alpha_2+\alpha_2\|C\|)D_2/a\notag\\
			&+\Lambda\alpha_2^2\|C-I\|\|C\|(1+1/\gamma)\frac{D_2}{2(1-\gamma)^2(1-|1-h_2|)}+4M\|C-I\|\alpha_2\Lambda/(1-\gamma)^2\Bigg)\notag\\
			&+D_1\Bigg((N+\Lambda/\gamma)M+2M+\alpha_2\|C\|D_2+\alpha_2(1-\alpha_2+\alpha_2\|C\|)D_2\notag\\
			&+\Lambda \alpha_2^2\|C\|\|C-I\|\frac{D_2}{2(1-\gamma)(1-|1-h_2|)}+4M\Lambda\alpha_2\|C-I\|/(1-\gamma)\Bigg)\notag\\
			&+\beta\|R\|\Bigg(\max\nolimits_{i=1}^N\|x_{i,1}\|_\infty/(2D_4\sqrt{1-|1-h_1|})+\frac{1}{1-|1-h_1|}\Bigg)\Bigg)\notag\\
			\leq& \sqrt{N}\Bigg(\|R-I\|\Bigg(\frac{\Lambda D\sqrt{\beta}}{2\sqrt{b}D_4}+\beta\Lambda\|R\|\sqrt{N}N\Bigg(2\max\nolimits_{i=1}^N\|x_{i,1}\|_\infty/b+\frac{2}{h_1b}\Bigg)\Bigg)+\|R-I\|\Lambda D_1\sqrt{N}\notag\\
			&\times\Bigg(\beta\Bigg(\frac{N}{1-\gamma}+\Lambda\Bigg)M+(2M+\alpha_2\|C\|D_2)/a+(1-\alpha_2+\alpha_2\|C\|)D_2\beta/a\notag\\
			&+\beta\Lambda\|C-I\|\|C\|(1+1/\gamma)\frac{2D_2}{a^2h_2}+4M\|C-I\|\Lambda/(ab)\Bigg)+D_1\Bigg((N+\Lambda/\gamma)M+2M\notag\\
			&+\alpha_2\|C\|D_2+\alpha_2(1-\alpha_2+\alpha_2\|C\|)D_2+\Lambda \alpha_2\|C-I\|\|C\|\notag\\
			&\times\frac{D_2}{a h_2}+4M\Lambda\|C-I\|/a\Bigg)+\beta\|R\|\Bigg(\max\nolimits_{i=1}^N\|x_{i,1}\|_\infty/(2D_4\sqrt{h_1})+\frac{1}{h_1}\Bigg)\Bigg),\label{lemma629}
		\end{align}
		from (\ref{yt}), Assumption \ref{B2}, Lemma \ref{lemma52}, and $D_2\geq 6(N+\Lambda)M+12M+24M\Lambda\|C-I\|/a$, we have
		\begin{align}\label{lemma630}
			&\|y_{i,t+1}-y_{i,t}\|_\infty/\beta_{2,t}\notag\\
			\leq& \Bigg((N+\Lambda\gamma^{t-1})\|z_2\|+2M+\alpha_2\|C\|D_2+\alpha_2(1-\alpha_2+\alpha_2\|C\|)D_2\notag\\
			&+\alpha_2\|C-I\|\Lambda\sum_{l=2}^{t+1} \alpha_2\|C\|\|\hat{y}_l-y_l\|\gamma^{t-l}+4\alpha_2\|C-I\|M\Lambda/(1-\gamma)\Bigg)/\beta_{2,t}\notag\\
			\leq& 1/6+\alpha_2(2\|C-I\|\Lambda \|C\|/a+1-\alpha_2+\alpha_2\|C\|+\|C\|).
		\end{align}
		According to (\ref{lemma629}), (\ref{lemma65}), and $\max\nolimits_{i=1}^N \|x_{i,1}\|_\infty\leq \frac{D_4}{2\sqrt{h_1}}$, we have
		\begin{align}\label{lemma631}
			&\|x_{i,t+1}-x_{i,t}-h_1(\hat{x}_{i,t}-x_{i,t})\|_\infty/\beta_{1,t}\notag\\
			\leq& \|x_{i,t+1}-x_{i,t}\|_\infty/\beta_{1,t}+h_1\|\hat{x}_{i,t}-x_{i,t}\|/\beta_{1,t}\notag\\
			\leq& \sqrt{N}\Bigg(\|R-I\|\Bigg(\frac{\Lambda D\sqrt{\beta}}{2\sqrt{b}D_4}+\beta\Lambda\|R\|\sqrt{N}N\Bigg(2\max\nolimits_{i=1}^N\|x_{i,1}\|_\infty/b+\frac{2}{h_1b}\Bigg)\Bigg)+\|R-I\|\Lambda D_1\sqrt{N}\notag\\
			&\times\Bigg(\beta\Bigg(\frac{N}{1-\gamma}+\Lambda\Bigg)M+(2M+\alpha_2\|C\|D_2)/a+(1-\alpha_2+\alpha_2\|C\|)D_2\beta/a\notag\\
			&+\beta\Lambda\|C-I\|\|C\|(1+1/\gamma)\frac{2D_2}{a^2h_2}+4M\|C-I\|\Lambda/(ab)\Bigg)+D_1\Bigg((N+\Lambda/\gamma)M+2M\notag\\
			&+\alpha_2\|C\|D_2+\alpha_2(1-\alpha_2+\alpha_2\|C\|)D_2+\Lambda \alpha_2\|C-I\|\|C\|\notag\\
			&\times\frac{D_2}{a h_2}+4M\Lambda\|C-I\|/a\Bigg)+\beta\|R\|\Bigg(\max\nolimits_{i=1}^N\|x_{i,1}\|_\infty/(2D_4\sqrt{h_1})+\frac{1}{h_1}\Bigg)\Bigg)\notag\\
			&+h_1\Bigg(\max\nolimits_{i=1}^N\|x_{i,1}\|_\infty/(2D_4\sqrt{h_1})+\frac{1}{h_1}\Bigg)\notag\\
			\leq& K_x+\frac{1}{2},
		\end{align}
		from \eqref{lemma631} and $D_1\leq 1/F$, the conditions listed in $\Omega_{K_x}$ and $\Omega_K$ are satisfied for sufficiently small positive $\beta$ and $\alpha_2$ when  $m_1\alpha_2\leq\beta\leq m_2\alpha_2$. Hence, both sets are nonempty whenever $K_x\geq 1$. From Lemma \ref{lemma52},
		(\ref{lemma630}), (\ref{lemma66}),  (\ref{algorithm1}), and Assumptions \ref{B1} and \ref{B2}, we have
		\begin{align}\label{lemma632}
			&\|y_{i,t+1}-y_{i,t}-h_2(\hat{y}_{i,t}-y_{i,t})\|_\infty/\beta_{2,t}\notag\\
			\leq& 7/6+\alpha_2(2\|C-I\|\Lambda \|C\|/a+1-\alpha_2+\alpha_2\|C\|+\|C\|)\notag\\
			\leq& K_y+\frac{1}{2}.
		\end{align}
		From (\ref{lemma632}), the condition listed in $\Omega_{K_y}$ is satisfied for sufficiently small positive $\alpha_2$. We can easily know that when $K_y\geq 1$, $\Omega_{K_y}$ is not empty. Fix $\kappa\in[m_1,m_2]$ and set $\beta=\kappa\alpha_2$, where $m_1$ and $m_2$ are defined in Lemma \ref{lemma52}.
		By \eqref{lemma631}, $D_1\leq 1/F$, and the definition
		of the limit as $\beta\to 0$, the same parameter choice satisfies
		the defining conditions of both $\Omega_{K_x}$ and $\Omega_K$
		for sufficiently small $\beta>0$, provided that $K_x\geq 1$.
		Hence, $\Omega_{K_x}\cap\Omega_{K_y}\neq\varnothing$. The proof is complete.
	\end{IEEEproof}
\begin{remark}
	With an appropriate choice of $\alpha_2$, $\beta$, $h_1$, and $h_2$, we prove that both quantizers remain unsaturated when $K_x=K_y=1$.
\end{remark}

	\subsection{Dynamic regret analysis}
	
	For the performance evaluation of the proposed  optimization framework under bandwidth constraints, the following theorem establishes the explicit analytical upper bound on the global dynamic regret and generalises its asymptotic property. Let $b_1$ and $b_2$ denote the numbers of bits used to transmit the outputs of the quantizers $Q_{K_x}$ and $Q_{K_y}$, respectively.
	
	\begin{theorem}\label{theorem2}
		Suppose that all conditions and parameter configurations specified in Lemma \ref{theorem1} remain valid. If $(\alpha_1,\alpha_2,\beta,h_1,h_2)\in \Omega_{K_x}\cap \Omega_{K_y}$,  $(\beta_{1,t},\beta_{2,t})\in \Omega_K$,  $\alpha_2=\min\Bigg\{E_2/T^{\frac{1}{4}},f(T),$\\$\Bigg[\frac{2(2^{b_1-1}+\frac{1}{2}-m_0)}{m_s+\sqrt{m_s^2+4L_x(2^{b_1-1}+\frac{1}{2}-m_0)}}\Bigg]^2,\frac{2^{b_2-1}-\frac{2}{3}}{2\Lambda\|C-I\|\|C\|/a+\max\{1,\|C\|\}+\|C\|},\alpha_0\Bigg\}$, and $\beta=k\alpha_2$, where $E_2, k>0$, $f(T)=\sqrt{R_2(T)}/\sqrt{TR_1(T)}$, $m_s= \sqrt{N}\|R-I\|\Lambda D/(2\sqrt{b}D_4),$
		\begin{align*}
		    R_1(T)=& 4k/(3l\mu)+\|C-I\|\|C\|\Lambda C_1/(3l\mu a)+4C_1\|C-v\textbf{1}^T\|/(3l\mu)+u^TvNC_1,\\
		    R_2(T)=& \frac{4}{3l\mu}(\Lambda D/a+\Lambda\sqrt{B}C_1D_1D_4\sqrt{T}/a+\Lambda\|z_2-v\overline{z}_2\|/a+L\lambda k\sqrt{N}\|R-I\|(\Lambda D/a\notag\\
		    &+\Lambda\sqrt{N}C_1D_1D_4\sqrt{T}/a)+L\Lambda C_1D_1D_4\sqrt{T}+\Lambda V_T/a),\\
		    m_0=& \sqrt{N}(\|R-I\|\Lambda D_1\sqrt{N}(NM/b+4M\|C-I\|\Lambda/(ab))+D_1(N+\Lambda/\gamma_0)M\notag\\
		    &+4D_1M\Lambda\|C-I\|/a)+h_1(\max\nolimits_{i=1}^N \|x_{i,1}\|_\infty/(2D_4\sqrt{h_1})+1/h_1),\\
		    L_x=&\sqrt{N}(\|R-I\|\Lambda\|R\|\sqrt{N}N(2\max\nolimits_{i=1}^N \|x_{i,1}\|_\infty/b+2/(h_1b))+\|R-I\|\Lambda D_1\sqrt{N}(\Lambda M\notag\\
		    &+\max\{1,\|C\|\}D_2/a+2D_2\Lambda\|C-I\|\|C\|(1+1/\gamma_0)/(a^2h_2))+D_2\max\{1,\|C\|\}/k\notag\\
		    &+\Lambda\|C-I\|\|C\|D_2/(kah_2)+\|R\|(\max\nolimits_{i=1}^N \|x_{i,1}\|_\infty/(2\sqrt{h_1}D_4+1/h_1))),
		\end{align*}
	 and
	 \begin{align*}
	 	C_1=&(N+\Lambda)\|z_2\|+\Lambda\|C-I\|\|C\|D_2/a+4M\|C-I\|\Lambda/a+2M+\|C\|D_2,
	 \end{align*}
	 then the dynamic regret $R_T^D$ generated by the iterative process \eqref{algorithm1}--\text{\eqref{algorithm2}} satisfies the following explicit upper bound for any finite horizon $T\geq 1$:
		\begin{align}
			&R_T^D\notag\\
			\leq& \frac{M}{l}\Bigg(R_3(T)+R_1(T)\min\Bigg\{E_2/T^{\frac{1}{4}},f(T),\Bigg[\frac{2(2^{b_1-1}+\frac{1}{2}-m_0)}{m_s+\sqrt{m_s^2+4L_x(2^{b_1-1}+\frac{1}{2}-m_0)}}\Bigg]^2,\notag\\
			&\frac{2^{b_2-1}-\frac{2}{3}}{2\Lambda\|C-I\|\|C\|/a+\max\{1,\|C\|\}+\|C\|}\Bigg\}T+R_2(T)/\min\Bigg\{E_2/T^{\frac{1}{4}},f(T),\notag\\
			&\Bigg[\frac{2(2^{b_1-1}+\frac{1}{2}-m_0)}{m_s+\sqrt{m_s^2+4L_x(2^{b_1-1}+\frac{1}{2}-m_0)}}\Bigg]^2,\frac{2^{b_2-1}-\frac{2}{3}}{2\Lambda\|C-I\|\|C\|/a+\max\{1,\|C\|\}+\|C\|}\Bigg\}\Bigg),
		\end{align}
		where
		\begin{align*}
			R_3(T)=&\frac{4}{3l\mu}\Bigg(\frac{M\sqrt{T}}{lD_1D_4}\sum_{i=1}^N u_i\|x_{i,1}-x_1^*\|+4\Lambda k\|R\|D_1D_4\sqrt{T}/a\notag\\
			&+L\Lambda k^2\sqrt{N}\|R-I\|\Lambda\|R\|D_1D_4\sqrt{T}/a+L\Lambda\|R\|D_1D_4\sqrt{T}/b+\sqrt{T}P_T/(D_1D_4)\Bigg).
		\end{align*}
	\end{theorem}
	
	\begin{IEEEproof}
		From Lemma \ref{lemma52}, we know that $\lim_{\alpha_2\to 0}\gamma=1$, from the definition of limitation, for $\alpha_0>0$, if $\alpha_2\leq \alpha_0$, there exists a positive constant $\gamma_0$, such that $\gamma\geq \gamma_0$. From Lemma \ref{theorem1} and $\beta=k\alpha_2$, we know that when $\alpha_2\leq \min\Bigg\{\Bigg[\frac{2(2^{b_1-1}+\frac{1}{2}-m_0)}{m_s+\sqrt{m_s^2+4L_x(2^{b_1-1}+\frac{1}{2}-m_0)}}\Bigg]^2,$\\$\frac{2^{b_2-1}-\frac{2}{3}}{2\Lambda\|C-I\|\|C\|/a+\max\{1,\|C\|\}+\|C\|},\alpha_0\Bigg\}$, the quantizers $Q_{K_x}$ and $Q_{K_y}$ are unsaturated. From Lemmas \ref{lem6}, \ref{lemma6}, and Assumption \ref{B2}, we have
		\begin{align}
			&R_T^D\notag\\
			=& \sum_{i=1}^N\sum_{t=1}^T (f_t(x_{i,t})-f_t(x_t^*))\notag\\
			\leq& \frac{M}{l}\sum_{i=1}^N\sum_{t=1}^T u_i\|x_{i,t}-x_t^*\|\notag\\
			\leq& \frac{M}{l}\Bigg(\frac{4}{3l\mu\alpha_1}\sum_{i=1}^N u_i\|x_{i,1}-x_1^*\|+\frac{4}{3l\mu}\sum_{t=1}^T \|x_t-\textbf{1}\overline{x}_t\|+\frac{4\beta}{3l\mu\alpha_1}\sum_{t=1}^T \|x_t-\hat{x}_t\|\notag\\
			&+\frac{4}{3l\mu}\sum_{t=1}^T \|z_t-v\overline{z}_t\|+u^Tv\alpha_2N\sum_{t=1}^T \|y_t-\hat{y}_t\|+\frac{4}{3l\mu\alpha_1}P_T\Bigg),\label{theorem12}
		\end{align}
		from Lemmas \ref{theorem1}, \ref{lemmaA2},  and \ref{lem7}, we have
		\begin{align}\label{theorem13}
			&\sum_{t=1}^T \|x_{t+1}-\textbf{1}\overline{x}_t\|\notag\\
			\leq& \Lambda D/(1-\gamma)+\Lambda\beta\sqrt{N}\|R\|D_1D_4\sqrt{T}/(1-\gamma)+\Lambda\sqrt{N}C_1D_1D_4\sqrt{T}/(1-\gamma),
		\end{align}
		and
		\begin{align}\label{theorem14}
			&\sum_{t=1}^T \|z_t-v\overline{z}_t\|\notag\\
			\leq& \Lambda\|z_2-v\overline{z}_2\|/(1-\gamma)+\frac{L\Lambda}{1-\gamma}(\sqrt{N}\beta\|R-I\|(\Lambda D/(1-\gamma)+\Lambda\beta\sqrt{N}\|R\|D_1D_4\sqrt{T}/(1-\gamma)\notag\\
			&+\Lambda\sqrt{N}C_1D_1D_4\sqrt{T}/(1-\gamma))+\beta\|R\|D_1D_4\sqrt{T}+C_1D_1D_4\sqrt{T})+\frac{\alpha_2^2}{1-\gamma}\|C-I\|\|C\|\Lambda C_1T\notag\\
			&+\Lambda V_T/(1-\gamma)+\alpha_2C_1\|C-v\textbf{1}^T\|T.
		\end{align}
		From $K_x\leq 2^{b_1-1}$, $K_y\leq 2^{b_2-1}$, $\gamma\geq \gamma_0$, (\ref{theorem12}), (\ref{theorem13}), (\ref{theorem14}), Lemmas \ref{lemma52} and \ref{theorem1}, $\alpha_2=\min\Bigg\{E_2/T^{\frac{1}{4}},$\\$f(T),\Bigg[\frac{2(K_x+\frac{1} {2}-m_0)}{m_s+\sqrt{m_s^2+4L_x(K_x+\frac{1}{2}-m_0)}}\Bigg]^2,\frac{K_y-\frac{2}{3}}{2\Lambda\|C-I\|\|C\|/a+\max\{1,\|C\|\}+\|C\|},\alpha_0\Bigg\}$, and $\beta=k\alpha_2$, we can get the conclusion. The proof is complete.
	\end{IEEEproof}

    \begin{remark}
    	As $T\to \infty$, $E_2/T^{\frac{1}{4}}$ determines the value of $\alpha_2$, and it is of order $O(T^{-\frac{1}{4}})$. Thus, the upper bound given in Theorem \ref{theorem2} is of order $O(T^{\frac{3}{4}}+\sqrt{T}P_T+T^{\frac{1}{4}}V_T)$, where $P_T$ and $V_T$
    	measure the cumulative variation of the online optimization problem.
    	When $P_T=o(\sqrt{T})$ and $V_T=o(T^{\frac{3}{4}})$, the dynamic regret is sublinear.
    \end{remark}
	
	%\begin{remark}
	%   Theorem \ref{theorem2} establishes that the dynamic regret of the proposed algorithm scales as $R_T^D = O\big(\sum_{t=1}^T \beta_{1,t}\big)$. When $c_1=c_2=0$, $R_T^D$ is sublinear. Otherwise, $R_T^D$ is linear, and its linear term is relevant to $c_1$, $c_2$ and some network parameters.
	%\end{remark}
	
	\section{Numerical Simulation}
	
	To evaluate the practical performance of the proposed constrained online distributed optimization framework with limited communication data rate, we consider a real-world application to the online economic dispatch problem (EDP), inspired by the setups in \cite{48} and \cite{51}.
	
	The multi-agent network aims to collaboratively minimize
	the aggregate power generation cost over a finite horizon $T$:
	\begin{align}\label{EDP_primal}
		\min_{x_t \in \mathcal{X}}
		\sum_{i=1}^{50} C_i(x_{i,t}), \quad
		\text{s.t.} \quad
		\sum_{i=1}^{50} x_{i,t} = s_t,
		\quad t = 1,2,\dots,T,
	\end{align}
	where $x_t = [x_{1,t},\dots,x_{50,t}]^T
	\in \mathbb{R}^{50}$ represents the power outputs generated
	by the $50$ generation units. The local objective functions
	characterize quadratic cost structures specified as
	$C_i(x)=a_ix^2+b_ix$, where
	$a_1=a_5=0.04$, $a_2=a_4=0.03$, $a_3=0.035$,
	$b_1=2$, $b_2=3$, $b_3=b_4=4$, and $b_5=2.5$.
	For $i\in\{6,\dots,50\}$, the coefficients are given by $a_i=0.03+0.01\frac{\operatorname{mod}(17i,47)}{46}$ and $b_i =2+2\frac{\operatorname{mod}(13i,47)}{46}$.
	The constraint set $\mathcal{X}$ is defined as
	$\mathcal{X}=\{x\in\mathbb{R}^{50}\mid
	0\leq x_i\leq 10000,\ \forall i\in\{1,\dots,50\}\}$.
	
	To handle the coupling equality constraint in a distributed
	fashion, we formulate the global Lagrangian function as
	\begin{align*}
		L(x_t,\lambda_t)
		=\sum_{i=1}^{50}C_i(x_{i,t})
		-\lambda_t\left(\sum_{i=1}^{50}x_{i,t}-s_t\right),
	\end{align*}
	where $\lambda_t\in\mathbb{R}$ is the dual multiplier.
	Correspondingly, by defining individual local allocations as
	$s_{i,t}:=s_t/50$, the Lagrangian dual problem is
	\begin{align}\label{EDP_dual}
		&\max_{\lambda\in\mathbb{R}}
		\sum_{i=1}^{50}\Phi_{i,t}(\lambda), \notag\\
		&\text{where}\quad
		\Phi_{i,t}(\lambda):=
		\min_{x_{i,t}\in\mathcal{X}_i}
		\Big\{C_i(x_{i,t})-\lambda(x_{i,t}-s_{i,t})\Big\},
	\end{align}
	where $\mathcal{X}_i=[0,10000]$. Under strong duality,
	the optimal dual trajectory can be chosen within a compact
	convex region $\mathcal{X}'\subseteq\mathbb{R}$.
	
	We model a communication network consisting of $50$ localized processing nodes. In this scenario, the global real-time power demand $s_t$ cannot be globally acquired by any single agent. Instead, the non-stationary $s_t$ curve is driven by empirical real-world electricity grid records from January 1, 2024, to February 1, 2024, reflecting the aggregated load of five Australian states (NSW, QLD, SA, VIC, and TAS) published by the Australian Energy Market Operator (AEMO) (https://www.aemo.com.au/). The complete dataset comprises $8,928$ data points, from which an online decision horizon of $T = 1200$ is sampled.
	
\begin{figure}[htbp]
		\centering
		\subfloat[b][The communication network topology involved in this numerical experiment.]{
			\includegraphics[scale=0.3]{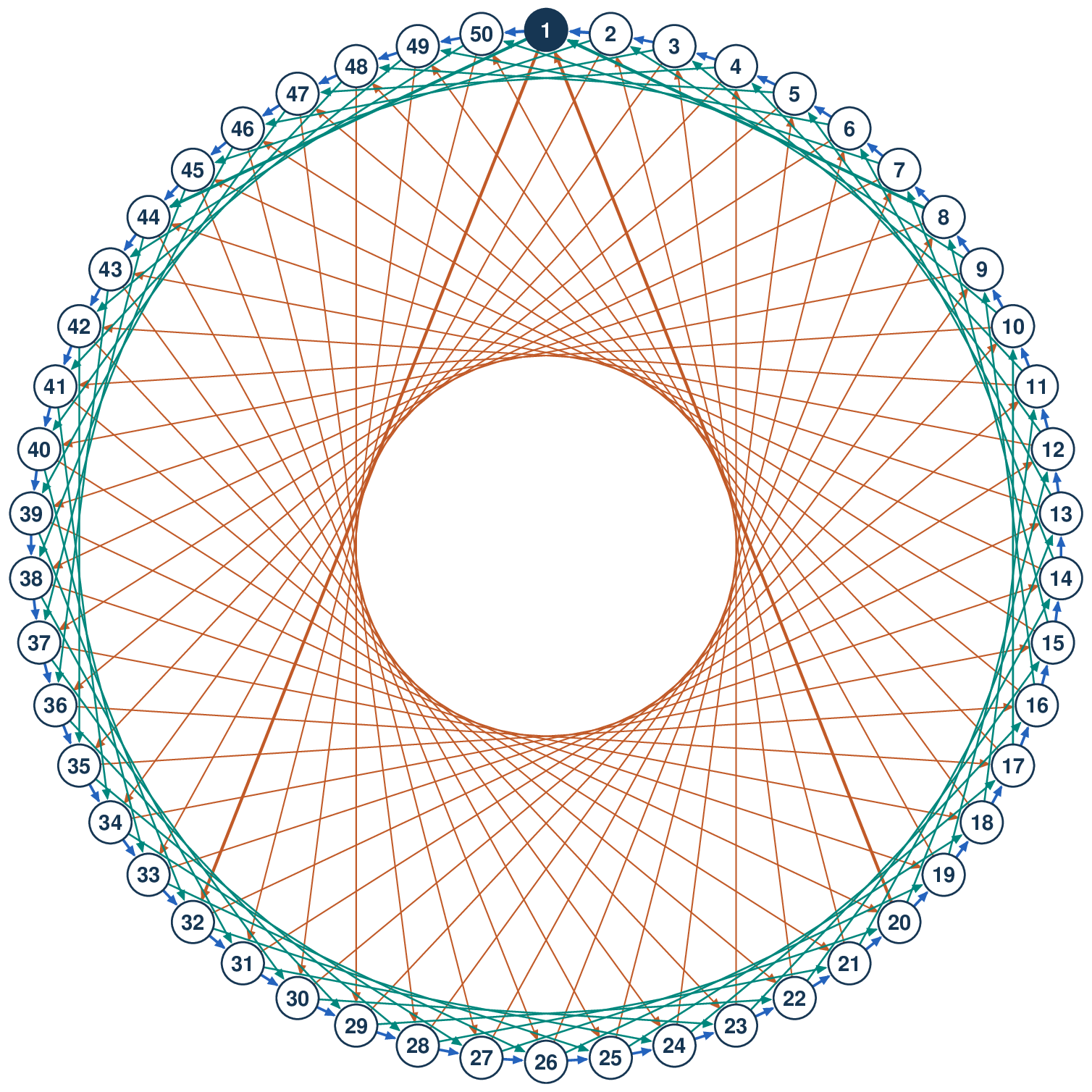}
			\label{5.1}}
		\hfill
		\subfloat[b][Dynamic regret comparison between the proposed online distributed optimization algorithm with limited communication data rate and its ideal communication counterpart.]{
			\includegraphics[scale=0.5]{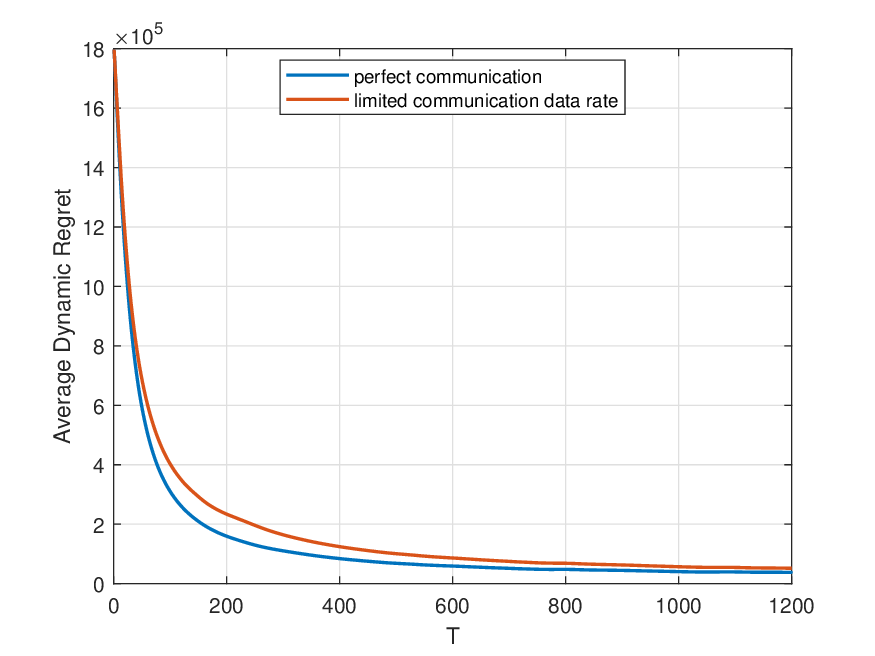}
			\label{5.2}}
		\hfill
		\subfloat[b][Performance of the proposed online distributed optimization algorithm with limited communication data rate in terms of dynamic regret for varying step sizes.]{
			\includegraphics[scale=0.5]{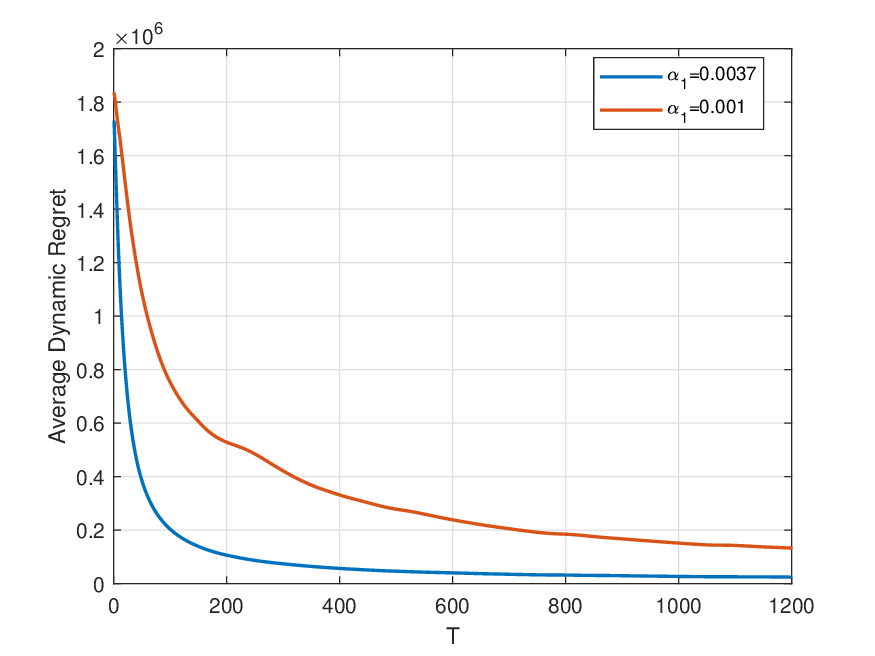}
			\label{5.3}}
		\caption{Network topology and dynamic regret performance of the proposed algorithm in the numerical experiment.}
	\end{figure}

	The network
	topology is shown in Fig. \ref{5.1}. Specifically, the
	column-stochastic matrix $C=[c_{ij}]_{50\times50}$ is
	configured as follows:
	\begin{align}\label{matrix_C}
		c_{ij}=
		\begin{cases}
			\displaystyle
			\frac{1+\operatorname{mod}(j,3)}
			{4+\operatorname{mod}(j,3)},
			& i=j,\\[6pt]
			\displaystyle
			\frac{1}{4+\operatorname{mod}(j,3)},
			& \operatorname{mod}(i-j,50)\in\{1,7,19\},\\[6pt]
			0, & \text{otherwise},
		\end{cases}
	\end{align}
	and the row-stochastic matrix $R$ is given by $R=C^T$.
	
	We first evaluate the performance of the proposed framework under the parameter configurations: $K_x = 1$, $K_y = 1$, $\beta_{1,t} =10/\sqrt{t}$, $\beta_{2,t} = 20$, $h_1 = 0.69$, $h_2 = 0.89$, $\alpha_2 = 0.01$, and $\beta = 0.015$. Fig. \ref{5.2} shows the dynamic regret trajectories of the proposed algorithm with $\alpha_1 = 0.002$ compared against its ideal communication counterpart. The empirical result shows that both scenarios successfully achieve sublinear dynamic regret bounds, although the ideal communication case naturally exhibits an enhanced tracking precision due to the absence of quantization noise. To examine the sensitivity of the step size, Fig. \ref{5.3} compares the dynamic regret under $\alpha_1 = 0.0037$ and $\alpha_1 = 0.001$. We observe that a relatively larger step size accelerates convergence, thereby leading to a tighter dynamic regret upper bound.
	
\begin{figure}
		\begin{center}
			\includegraphics[scale=0.5]{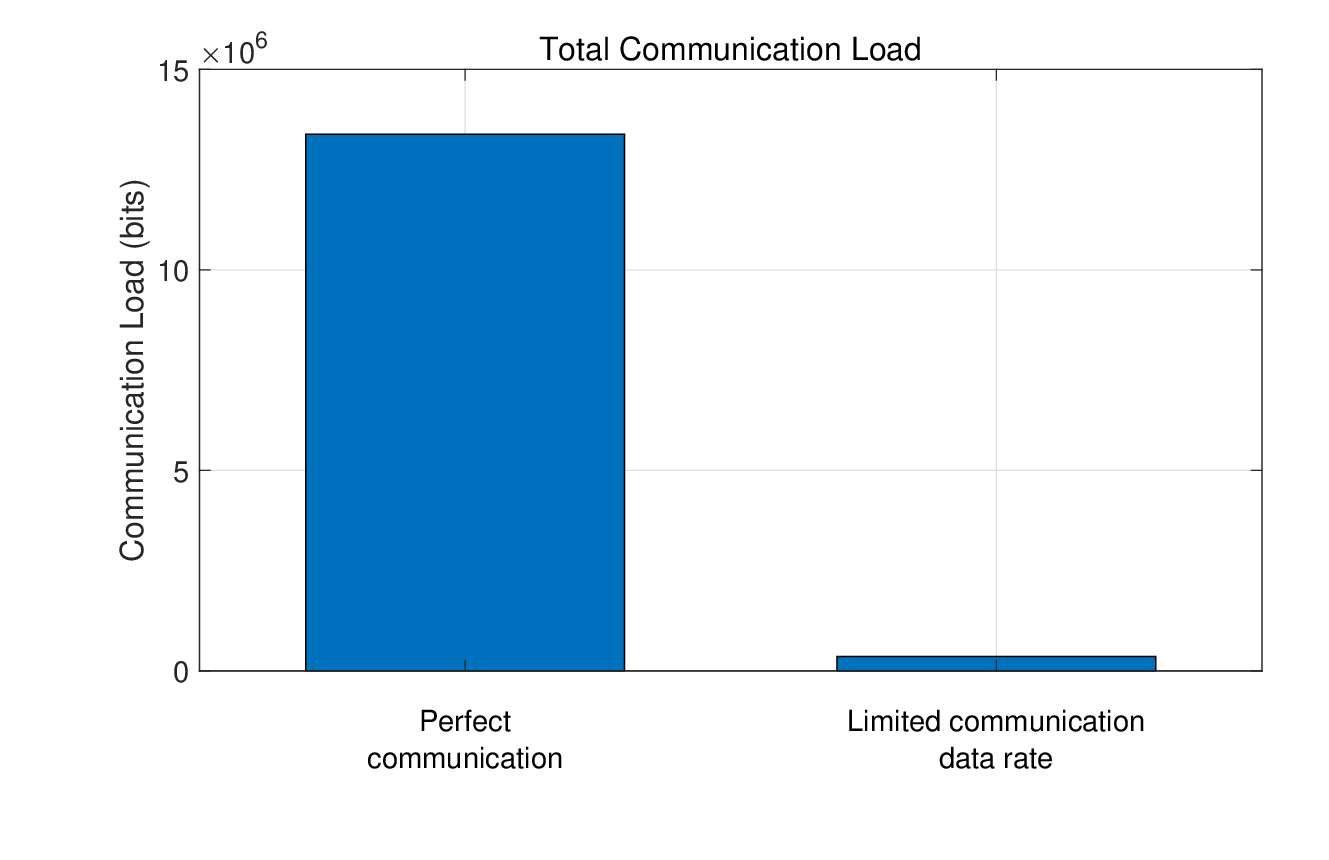}
			\caption{Communication load comparison between the proposed algorithm and its ideal communication counterpart.}
			\label{5.4}
		\end{center}
	\end{figure}

	Furthermore, we explicitly quantify the total communication overhead using the benchmarking evaluation criterion from \cite{52}. As shown in Fig. \ref{5.4}, the cumulative transmission load is 13382400 bits under ideal communication and 360000 bits with limited communication data rate. This remarkable contrast implies that the proposed finite-bit encoding-decoding scheme yields an impressive $97.31\%$ reduction in communication overhead while strictly preserving the algorithm's capability to track time-varying global optimal trajectories.
	
	To validate the efficacy of the proposed algorithm, Figs. \ref{5.8}--\ref{5.12} show the real-time tracking behavior of the power network. The aggregate power output of the 50 generation units closely tracks the time-varying load profiles across the five Australian states.
	%\vspace{-30mm}
	\begin{figure}[htbp]
		\centering
		\subfloat[b][QLD experimental results: total power generation and aggregate demand across 50 nodes.]{
			\includegraphics[scale=0.5]{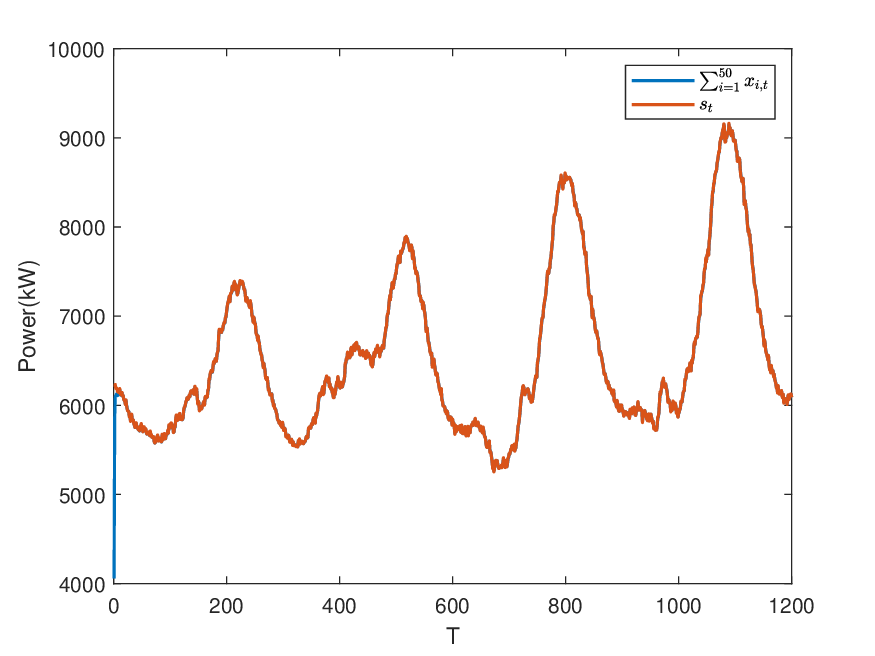}
			\label{5.8}}
		\hfill
		\subfloat[b][NSW experimental results: total power generation and aggregate demand across 50 nodes.]{
			\includegraphics[scale=0.5]{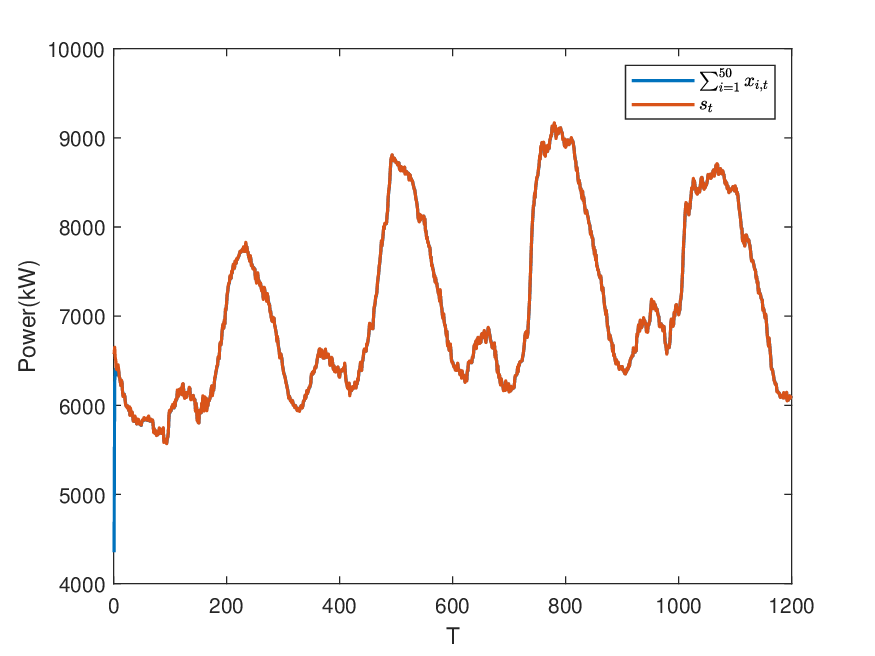}
			\label{5.9}}
		\hfill
		\subfloat[b][SA experimental results: total power generation and aggregate demand across 50 nodes.]{
			\includegraphics[scale=0.5]{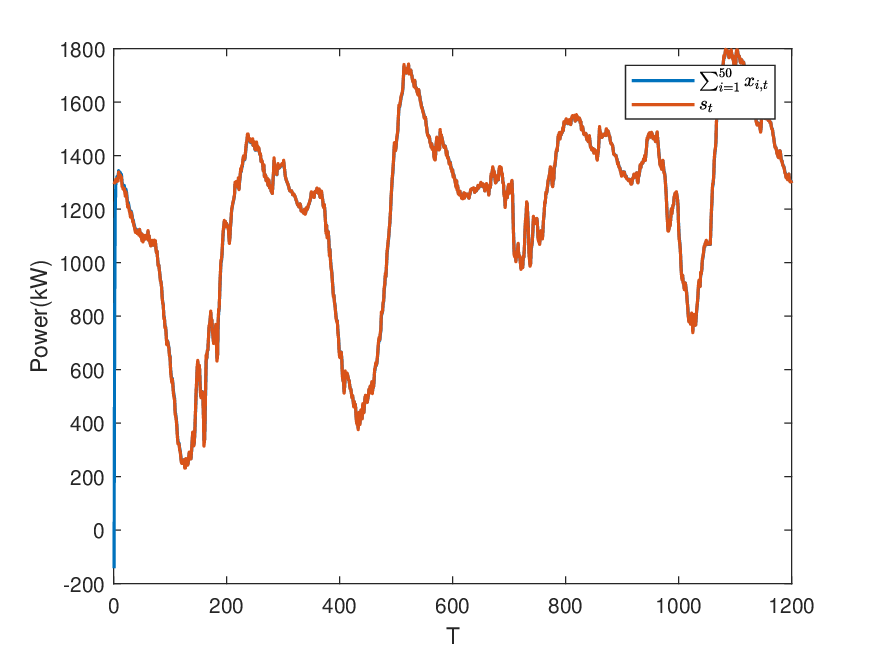}
			\label{5.10}}
		\hfill
		\subfloat[b][VIC experimental results: total power generation and aggregate demand across 50 nodes.]{
			\includegraphics[scale=0.5]{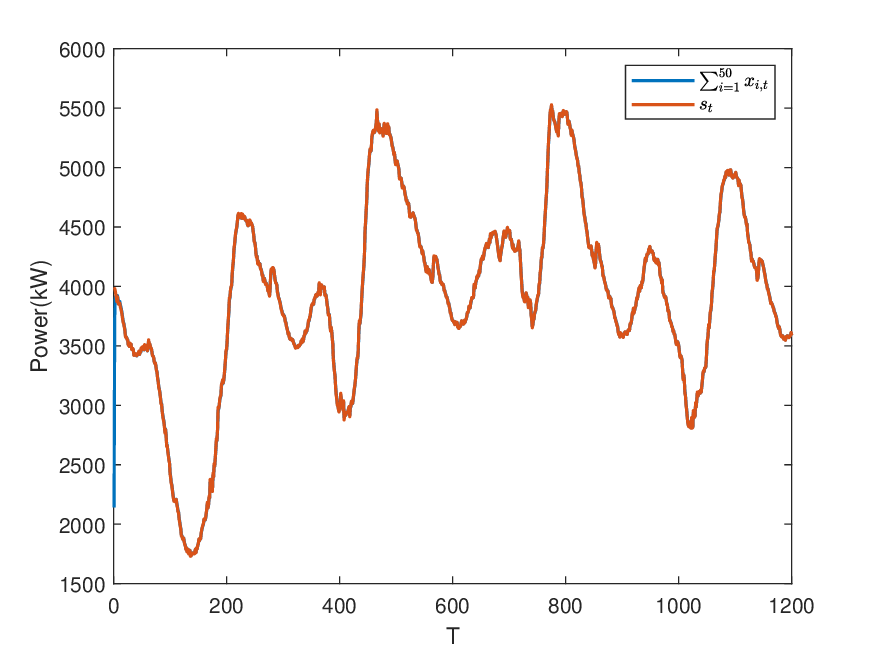}
			\label{5.11}}
	\end{figure}
	\addtocounter{figure}{1}
	\begin{figure}
		\ContinuedFloat
		\centering
		\subfloat[b][TAS experimental results: total power generation and aggregate demand across 50 nodes.]{
			\includegraphics[scale=0.5]{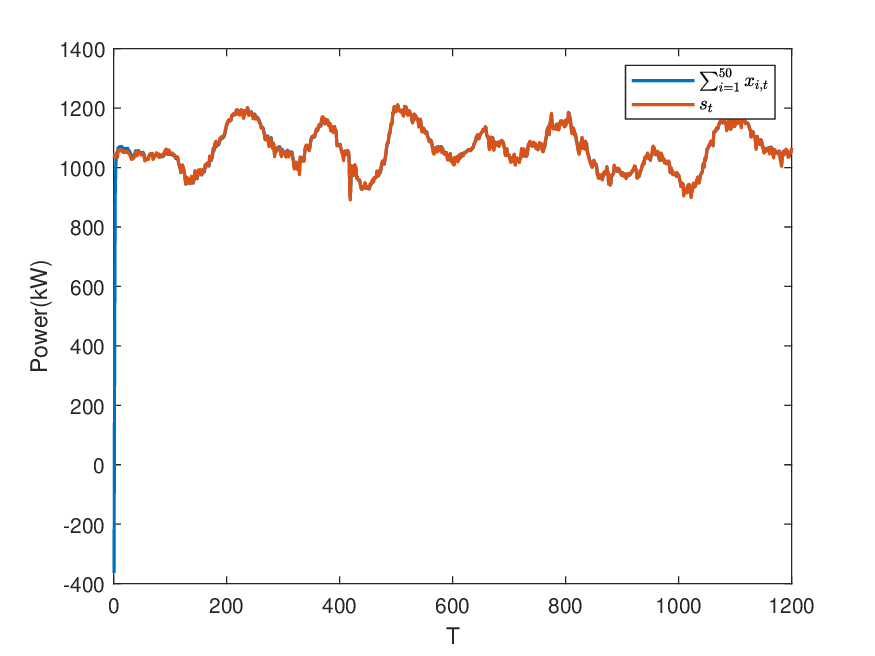}
			\label{5.12}}
		\caption{Total power generation and aggregate demand across 50 nodes under the experimental results under 5 states.}
	\end{figure}
	
\begin{figure}
		\centering
		\includegraphics[scale=0.5]{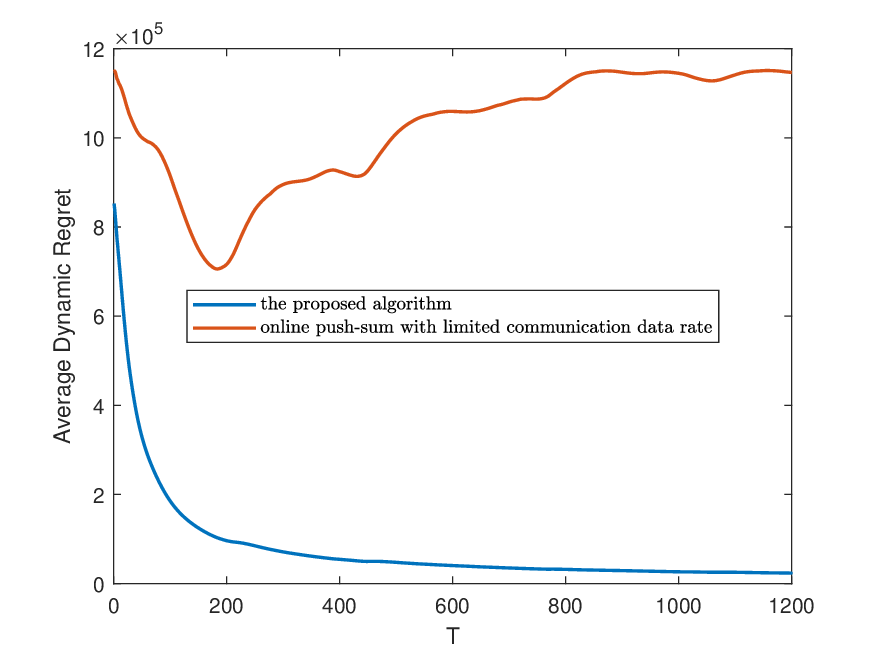}
		\caption{VIC experimental results: comparison of dynamic regret between the proposed algorithm and the online Push-Sum algorithm with limited communication data rate.}
		\label{5.13}
	\end{figure}

	To demonstrate the superiority of the proposed framework, we perform a rigorous comparative study against the state-of-the-art online  Push--Sum algorithm with limited communication data rate modified from \cite{8}. The algorithms are evaluated using the empirical grid data from the VIC state, with the parameters specified as: $K_x = 1$, $K_y = 1$, $\beta_{1,t} = 10/\sqrt{t}$, $\beta_{2,t} = 20$, $h_1 = 0.69$, $h_2 = 0.89$, $\alpha_2 = 0.01$, $\beta = 0.015$, and $\alpha_1 = 0.002$. As shown in Fig.~\ref{5.13}, we identify a potential vulnerability of the traditional Push--Sum
	design under coarse quantization. The scalar weights used for normalization in the Push--Sum protocol may become zero due to the zero-output region of the quantizer, leading to a division-by-zero problem. To prevent this degeneracy and ensure numerical stability, we introduce an additional scaling mechanism for the Push--Sum baseline by multiplying the prediction residual of the weight variable by a factor of $2500$ prior to quantization and applying the inverse scaling at the decoder. In contrast, the proposed algorithm operates without this additional scaling mechanism.%As illustrated in Fig. \ref{5.13}, we highlight a structural vulnerability of the traditional Push--Sum design: due to the nonlinear hard-clipping effects of coarse quantization, the critical scalar weight variables in the Push--Sum protocol can easily diminish to zero, triggering algorithm collapse via division-by-zero singularities. To prevent this degeneracy and ensure numerical viability, we implement an artificial numerical regularization scheme for the Push--Sum baseline by scaling the weight variable by a sufficiently large constant prior to quantization, which is subsequently inverted at the receiver side. In  contrast, our proposed algorithm operates reliably using the standard, un-regularized quantization procedure.
	
	As shown by the comparative trajectories in Fig. \ref{5.13}, even with this tailored numerical protection granted to the Push--Sum algorithm, its average dynamic regret under identical choice of $Q_{K_x}$ and $Q_{K_y}$  remains significantly worse than that of the proposed algorithm. This outcome underscores the numerical stability and tracking accuracy of the proposed algorithm.
	%\addtocounter{figure}{1}
	
	\section{Conclusion}
	
	We proposed a novel online distributed Push--Pull algorithm with limited communication data rate and a two-parameter differential encoding-decoding scheme to solve constrained online optimization problems over unbalanced graphs with limited communication data rate. By deriving explicit parameter domains to guarantee quantizers' unsaturation, we rigorously proved that the algorithm achieves sublinear dynamic regret. The theoretical results were validated via a real-world online economic dispatch simulation. Future extensions will focus on addressing communication delays, time-varying networks, and gradient-free feedback environments (\cite{25,26}), as well as further tightening the theoretical upper bounds of the dynamic regret.
	%\newpage
	%\renewcommand\refname{References}%xin修改中文参考文献
	%\section*{References}

	%\newpage
	\appendix
	
	\section{Necessary Lemmas}
	
	\begin{lemma}[\cite{34}]\label{lem6}
		Under Assumption \ref{AS3}, there exist unique positive left and right Perron--Frobenius eigenvectors $u, v \in \mathbb{R}^N$ associated with the network weight matrices $R$ and $C$, respectively, satisfying:
		$
		u^T R = u^T, C v = v,$ and $ u^T \mathbf{1} = v^T \mathbf{1} = 1,
		$
		where $u_i > 0$ and $v_i > 0$ for all $i \in \mathcal{V}$.
	\end{lemma}
	\begin{lemma}\label{lemma52}
		If Assumption \ref{AS3} holds and there exist positive constants $m_1$ and $m_2$, such that $\alpha_2m_1\leq \beta\leq  \alpha_2m_2$, then there exists $\Lambda>0$, $\gamma\in (\max\{\rho((1-\alpha_2)I+\alpha_2C-v\textbf{1}^T),\rho((1-\beta)I+\beta R-\textbf{1}u^T)\},1)$, and $a, b>0$, such that $\max\{\rho((1-\alpha_2)I+\alpha_2C-v\textbf{1}^T),\rho((1-\beta)I+\beta R-\textbf{1}u^T)\}<\min\{1-a\alpha_2,1-b\beta\}$, $\|((1-\alpha_2)I+\alpha_2C-v\textbf{1}^T)^t\|\leq \Lambda\gamma^t$, $\|((1-\alpha_2)I+\alpha_2C)^t-v\textbf{1}^T\|\leq \Lambda\gamma^t$, $\|((1-\beta)I+\beta R)^t-\textbf{1}u^T\|\leq \Lambda\gamma^t$, and $\|((1-\beta)I+\beta R-\textbf{1}u^T)^t\|\leq \Lambda\gamma^t$.
	\end{lemma}
	\begin{IEEEproof}
		Let $S=\{x\in\mathbb{R}^N \mid \mathbf{1}^{T}x=0\}$, and let
		$\{s_1,\ldots,s_{N-1}\}$ be a basis of $S$. Define
		$V=[s_1,\ldots,s_{N-1}]$. Since $\mathbf{1}^{T}C=\mathbf{1}^{T}$,
		for every $x\in S$, we have
		$\mathbf{1}^{T}Cx=\mathbf{1}^{T}x=0$.
		Thus, $S$ is invariant under $C$, and there exists a matrix
		$B\in\mathbb{R}^{(N-1)\times(N-1)}$ such that $CV=VB$. Define $T=[v,V]$. By Lemma~\ref{lem6}, $\mathbf{1}^{T}v=1$,
		so $v\notin S$. Since the columns of $V$ form a basis of $S$,
		the columns of $T$ form a basis of $\mathbb{R}^N$, and hence
		$T$ is invertible. Using $Cv=v$ and $CV=VB$, we obtain $CT=[Cv,CV]=[v,VB]
		=T\begin{pmatrix}
			1 & \textbf{0}\\
			\textbf{0} & B
		\end{pmatrix},$ which implies $T^{-1}CT=
		\begin{pmatrix}
			1 & \textbf{0}\\
			\textbf{0} & B
		\end{pmatrix}.$ Moreover, since $\mathbf{1}^{T}v=1$ and $\mathbf{1}^{T}V=\textbf{0}$, we have $(v\mathbf{1}^{T})T
		=[v\mathbf{1}^{T}v,v\mathbf{1}^{T}V]
		=[v,\textbf{0}]
		=T\begin{pmatrix}
			1 & \textbf{0}\\
			\textbf{0} & \textbf{0}
		\end{pmatrix}.$ Therefore, $T^{-1}(v\mathbf{1}^{T})T=
		\begin{pmatrix}
			1 & \textbf{0}\\
			\textbf{0} & \textbf{0}
		\end{pmatrix}.$ Combining these identities yields $T^{-1}\bigl((1-\alpha_2)I_N+\alpha_2 C-v\mathbf{1}^{T}\bigr)T
		=
		\begin{pmatrix}
			0 & \textbf{0}\\
			\textbf{0} & (1-\alpha_2)I_{N-1}+\alpha_2 B
		\end{pmatrix}.$ From Assumption \ref{AS3} and the theory of matrix analysis, we know that the eigenvalues of $(1-\alpha_2)I+\alpha_2C-v\textbf{1}^T$ are composed of $0$ and the eigenvalues of $(1-\alpha_2)I+\alpha_2B$, where $\rho(B)<1$. Then, there exists $a'\in (0,1)$, such that $\rho((1-\alpha_2)I+\alpha_2C-v\textbf{1}^T)< 1-a'\alpha_2$. By Corollary 5.6.14 in \cite{33}, there exist $\Lambda_1>0$ and $\gamma_1\in (\rho((1-\alpha_2)I+\alpha_2C-v\textbf{1}^T),1)$, such that $\|((1-\alpha_2)I+\alpha_2C-v\textbf{1}^T)^t\|\leq \Lambda_1\gamma_1^t$. Similarly, we can prove that $\rho((1-\beta)I+\beta R-\textbf{1}u^T)< 1-b'\beta$ and  $\|((1-\beta)I+\beta R-\textbf{1}u^T-\textbf{1}u^T)^t\|\leq \Lambda_2\gamma_2^t$, where $b>0$, $\Lambda_2>0$, and $\gamma_2\in (\rho((1-\beta)I+\beta R-\textbf{1}u^T),1)$. Thus, we have $\|((1-\alpha_2)I+\alpha_2C-v\textbf{1}^T)^t\|\leq \Lambda\gamma^t$ and $\|((1-\beta)I+\beta R-\textbf{1}u^T)^t\|\leq \Lambda\gamma^t$, where $\Lambda=\max\{\Lambda_1,\Lambda_2\}$ and $\gamma=\max\{\gamma_1,\gamma_2\}$. According to Lemma \ref{lem6}, we have  $((1-\alpha_2)I+\alpha_2C)^t-v\textbf{1}^T=((1-\alpha_2)I+\alpha_2C-v\textbf{1}^T)^t$, and $((1-\beta)I+\beta R)^t-\textbf{1}u^T=((1-\beta)I+\beta R-\textbf{1}u^T)^t$, then we have $\|((1-\beta)I+\beta R)^t-\textbf{1}u^T\|\leq \Lambda\gamma^t$ and  $\|((1-\alpha_2)I+\alpha_2C)^t-v\textbf{1}^T\|\leq \Lambda\gamma^t$. Denote $a=\min\{a',m_1b'\}/2$ and $b=\min\{b',a'/m_2\}/2$. From $m_1\alpha_2\leq \beta\leq m_2\alpha_2$, we have $a\alpha_2\leq \min\{a'\alpha_2,b'\beta\}/2$ and $b\beta\leq \min\{a'\alpha_2,b'\beta\}/2$. Let $d_1=\min\{a'\alpha_2,b'\beta\}>0$, then  $\max\{\rho((1-\alpha_2)I+\alpha_2C-v\textbf{1}^T),\rho((1-\beta)I+\beta R-\textbf{1}u^T)\}\leq 1-d_1<1-d_1/2\leq \min\{1-a\alpha_2,1-b\beta\}$.
	\end{IEEEproof}
	\begin{lemma}\label{lemmaA2}
		If Assumptions \ref{B2} and \ref{AS3} hold, then
		\begin{align}
			\|z_{t+1}\|\leq& (N+\Lambda\gamma^{t-1})\|z_2\|+\Lambda\sum_{l=2}^{t-1} \alpha_2^2\|C-I\|\|C\|\gamma^{t-1-l}\|\hat{y}_l-y_l\|+4M\|C-I\|\alpha_2\Lambda/(1-\gamma)\notag\\
			&+2M+\alpha_2\|C\|\|\hat{y}_t-y_t\|,
		\end{align}
	    \begin{align}
	    	\|x_{t+1}-\textbf{1}\overline{x}_{t+1}\|\leq& \Lambda D\gamma^t+\Lambda \sum_{l=1}^t \gamma^{t+1-l}(\beta\sqrt{N}\|R\|\|\hat{x}_{l}-x_{l}\|+\alpha_1\sqrt{N}\|y_l-y_{l-1}\|),
	    \end{align}
	    and
	    \begin{align}
	    	\|x_{t+1}-x_t\|\leq& \sqrt{N}(\beta\|R-I\|\|x_t-\textbf{1}\overline{x}_t\|+\beta\|R\|\|\hat{x}_t-x_t\|+\alpha_1\|z_{t}\|).
	    \end{align}
	\end{lemma}
	\begin{IEEEproof}
		From (\ref{yt}), we have
		\begin{align}
			&z_{t+1}\notag\\
			=&((1-\alpha_2)I+\alpha_2C)z_t+\nabla F_{t+1}(x_{t+1})-\nabla F_t(x_t)+\alpha_2C(\hat{y}_t-y_t+y_{t-1}-\hat{y}_{t-1})\notag\\
			=&((1-\alpha_2)I+\alpha_2C)^{t-1}z_2\notag\\
			&+\sum_{l=2}^{t}((1-\alpha_2)I+\alpha_2C)^{t-l}(\nabla F_{l+1}(x_{l+1})-\nabla F_l(x_l)+\alpha_2C(\hat{y}_l-y_l+y_{l-1}-\hat{y}_{l-1}))\notag\\
			=&((1-\alpha_2)I+\alpha_2C)^{t-1}z_2+\nabla F_{t+1}(x_{t+1})-\nabla F_2(x_2)+\alpha_2C(\hat{y}_t-y_t)\notag\\
			&+\sum_{l=2}^{t-1}(((1-\alpha_2)I+\alpha_2C)^{t-l}-((1-\alpha_2)I+\alpha_2C)^{t-1-l})(\nabla F_{l+1}(x_{l+1})-\nabla F_2(x_2)\notag\\
			&+\alpha_2C(\hat{y}_l-y_l+y_{1}-\hat{y}_{1})).\label{A.2.1}
		\end{align}
		From (\ref{A.2.1}), Assumption \ref{B2}, and Lemma \ref{lemma52}, we have
		\begin{align*}
			\|z_{t+1}\|\leq& (N+\Lambda\gamma^{t-1})\|z_2\|+2M+\alpha_2\|C\|\|\hat{y}_t-y_t\|+\alpha_2\|C-I\|\Lambda\sum_{l=2}^{t-1} \gamma^{t-1-l}(2M\notag\\
			&+\alpha_2\|C\|\|\hat{y}_l-y_l\|)\notag\\
			\leq& (N+\Lambda\gamma^{t-1})\|z_2\|+\Lambda\sum_{l=2}^{t-1} \alpha_2^2\|C-I\|\|C\|\gamma^{t-1-l}\|\hat{y}_l-y_l\|+4M\|C-I\|\alpha_2\Lambda/(1-\gamma)\notag\\
			&+2M+\alpha_2\|C\|\|\hat{y}_t-y_t\|.
		\end{align*}
		From (\ref{xt}), we have
		\begin{align}
			x_{t+1}=&((1-\beta)I+\beta R)x_t+\epsilon_t\notag\\
			=&((1-\beta)I+\beta R)^tx_1+\sum_{l=1}^t ((1-\beta)I+\beta R)^{t+1-l}\epsilon_{l},\label{A.2.2}
		\end{align}
		where $\epsilon_t=\mathcal{P}_{\mathcal{X}^N} \left[ (1-\beta)x_{t} + \beta R \hat{x}_{t} - \alpha_1(y_{t+1} - y_{t}) \right]-((1-\beta)I+\beta R)x_t$. From (\ref{A.2.2}), we have
		\begin{align}
			\textbf{1}\overline{x}_{t+1}=&\textbf{1}u^Tx_1+\sum_{l=1}^t \textbf{1}u^T \epsilon_{l}.\label{A.2.3}
		\end{align}
		From (\ref{A.2.2}) and (\ref{A.2.3}), we have
		\begin{align*}
			&\|x_{t+1}-\textbf{1}\overline{x}_{t+1}\|\notag\\
			\leq& \|((1-\beta)I+\beta R)^t-\textbf{1}u^T\|\|x_1\|+\sum_{l=1}^t \|((1-\beta)I+\beta R)^{t+1-l}-\textbf{1}u^T\|\|\epsilon_{l}\|\notag\\
			\leq& \Lambda D\gamma^t+\Lambda \sum_{l=1}^t \gamma^{t+1-l}\|\epsilon_{l}\|\notag\\
			\leq& \Lambda D\gamma^t+\Lambda \sum_{l=1}^t \gamma^{t+1-l}(\beta\sqrt{N}\|R\|\|\hat{x}_{l}-x_{l}\|+\alpha_1\sqrt{N}\|y_l-y_{l-1}\|).
		\end{align*}
		From (\ref{xt}), we have
		\begin{align*}
			\|x_{t+1}-x_t\|\leq& \sqrt{N}(\beta\|R-I\|\|x_t-\textbf{1}\overline{x}_t\|+\beta\|R\|\|\hat{x}_t-x_t\|+\alpha_1\|z_{t}\|).
		\end{align*}
		The proof is complete.
	\end{IEEEproof}
	\begin{lemma}\label{lem7}
		If Assumptions \ref{AS1} and \ref{AS3} hold, then
		\begin{align}
			&\|z_{t+1}-v\overline{z}_{t+1}\|\notag\\
			\leq& \Lambda\gamma^{t-1}\|z_{2}-v\overline{z}_{2}\|+L\sum_{l=2}^{t} \Lambda\gamma^{t-l}\|x_{l+1}-x_l\|+\alpha_2^2\|C-I\|\|C\|\sum_{l=2}^{t-1} \Lambda\gamma^{t-1-l} \|\hat{y}_l-y_l\|\notag\\
			&+\sum_{l=2}^{t} \Lambda\gamma^{t-l}\sup_{x\in \mathcal{X}^N} \|\nabla F_{l+1}(x)-\nabla F_l(x)\|+\alpha_2\|C-v\textbf{1}^T\|\|\hat{y}_t-y_t\|.
		\end{align}
	\end{lemma}
	\begin{IEEEproof}
		From (\ref{yt}), we know that
		\begin{align}\label{A.3.1}
			&z_{t+1}-v\overline{z}_{t+1}\notag\\
			=&((1-\alpha_2)I+\alpha_2C-v\textbf{1}^T)(z_{t}-v\overline{z}_{t})+(I-v\textbf{1}^T)(\nabla F_{t+1}(x_{t+1})-\nabla F_t(x_t))\notag\\
			&+\alpha_2(C-v\textbf{1}^T)(\hat{y}_t-y_t+y_{t-1}-\hat{y}_{t-1})\notag\\
			=& ((1-\alpha_2)I+\alpha_2C-v\textbf{1}^T)^{t-1}(z_{2}-v\overline{z}_{2})+\sum_{l=2}^{t} ((1-\alpha_2)I+\alpha_2C-v\textbf{1}^T)^{t-l}\notag\\
			&\times (\nabla F_{l+1}(x_{l+1})-\nabla F_l(x_l))+\sum_{l=2}^{t-1}(((1-\alpha_2)I+\alpha_2C-v\textbf{1}^T)^{t-l}\notag\\
			&-((1-\alpha_2)I+\alpha_2C-v\textbf{1}^T)^{t-1-l})\alpha_2C(\hat{y}_l-y_l+y_{1}-\hat{y}_{1})+\alpha_2(C-v\textbf{1}^T)(\hat{y}_t-y_t),
		\end{align}
		from (\ref{A.3.1}), Lemma \ref{lemma52}, and Assumption \ref{AS1}, we have
		\begin{align*}
			&\|z_{t+1}-v\overline{z}_{t+1}\|\notag\\
			\leq& \Lambda\gamma^{t-1}\|z_{2}-v\overline{z}_{2}\|+\sum_{l=2}^{t} \Lambda\gamma^{t-l}\|\nabla F_{l+1}(x_{l+1})-\nabla F_l(x_l)\|+\alpha_2^2\|C-I\|\|C\|\sum_{l=2}^{t-1} \Lambda\gamma^{t-1-l} \|\hat{y}_l-y_l\|\notag\\
			&+\alpha_2\|C-v\textbf{1}^T\|\|\hat{y}_t-y_t\|\notag\\
			\leq& \Lambda\gamma^{t-1}\|z_{2}-v\overline{z}_{2}\|+L\sum_{l=2}^{t} \Lambda\gamma^{t-l}\|x_{l+1}-x_l\|+\alpha_2^2\|C-I\|\|C\|\sum_{l=2}^{t-1} \Lambda\gamma^{t-1-l} \|\hat{y}_l-y_l\|\notag\\
			&+\sum_{l=2}^{t} \Lambda\gamma^{t-l}\sup_{x\in \mathcal{X}^N} \|\nabla F_{l+1}(x)-\nabla F_l(x)\|+\alpha_2\|C-v\textbf{1}^T\|\|\hat{y}_t-y_t\|.
		\end{align*}
		The proof is complete.
	\end{IEEEproof}
	
	\begin{lemma}\label{lemma31}
		If Assumptions \ref{AS1} and \ref{AS2} hold, and $0<\gamma\leq \frac{\mu}{2(L^2-9\mu^2/16)}$, then for any $x\in\mathcal{X}$, we have
		$$
		\|x-\gamma\nabla f_t(x)+\gamma\nabla f_t(x_t^*)-x_t^*\|\leq (1-3\gamma\mu/4)\|x-x_t^*\|.
		$$
	\end{lemma}
	\begin{IEEEproof}
		From Assumptions \ref{AS1}, \ref{AS2}, and  $0<\gamma\leq \frac{\mu}{2(L^2-9\mu^2/16)}$, we have
		\begin{align*}
			&\|x-\gamma\nabla f_t(x)+\gamma\nabla f_t(x_t^*)-x_t^*\|^2\notag\\
			=&\|x-x_t^*\|^2+\gamma^2\|\nabla f_t(x)-\nabla f_t(x_t^*)\|^2-2\gamma(x-x_t^*,\nabla f_t(x)-\nabla f_t(x_t^*))\notag\\
			\leq& (1-2\gamma\mu+\gamma^2L^2)\|x-x_t^*\|^2\notag\\
			\leq&(1-3\gamma\mu/4)^2\|x-x_t^*\|^2.
		\end{align*}
		Thus, we have
		\begin{align*}
			\|x-\gamma\nabla f_t(x)+\gamma\nabla f_t(x_t^*)-x_t^*\|\leq&(1-3\gamma\mu/4)\|x-x_t^*\|.
		\end{align*}
		This completes the proof.
	\end{IEEEproof}
	\begin{lemma}\label{lemma51}(\cite{41})
		For a given nonempty closed and convex set $\mathcal{X}\in\mathbb{R}^m$, projection operator $\mathcal{P}_\mathcal{X}(\cdot)$ is defined as $\mathcal{P}_\mathcal{X}(x)=\arg\min_{y\in\mathcal{X}}\|x-y\|$, which meets
		$$
		\|\mathcal{P}_\mathcal{X}(x)-\mathcal{P}_\mathcal{X}(y)\|\leq \|x-y\|, \forall x, y\in\mathbb{R}^m.
		$$
	\end{lemma}
	\begin{lemma}\label{lemma6}
		Suppose that Assumptions \ref{B1}, \ref{AS1}, \ref{AS2}, and \ref{AS3} hold. Let the algorithm step sizes satisfy $\alpha_2 \in (0,1)$ and $\beta \in (0,1)$, then
		\begin{align}
			&\sum_{i=1}^N u_i\|x_{i,t+1}-x_{t+1}^*\|\notag\\
			\leq& (1-\frac{3\alpha_1 l\mu}{4})\sum_{i=1}^N u_i\|x_{i,t}-x_t^*\|+(2L\beta+Lu^TvN+Lu^Tv)\alpha_1\|x_t-\textbf{1}\overline{x}_t\|+\beta\|x_t-\hat{x}_t\|\notag\\
			&+\alpha_1\|z_t-v\overline{z}_t\|+\alpha_1 u^Tv\alpha_2N\|y_{t-1}-\hat{y}_{t-1}\|+\|x_{t+1}^*-x_t^*\|.
		\end{align}
	\end{lemma}
	
	\begin{IEEEproof}
		From the algorithm (\ref{algorithm1})-(\ref{algorithm2}) and Lemma \ref{lem6}, we have
		%\par
		\setlength{\jot}{0pt}
		\begin{align}
			&(1-\beta)x_{i,t}+\beta \sum_{j=1}^N r_{ij}\hat{x}_{j,t}-\alpha_1({y}_{i,t}-{y}_{i,t-1})-x_{t}^*+\alpha_1 v_i\nabla f_t(x_t^*)\notag\\
			=&(1-\beta)x_{i,t}+\beta \sum_{j=1}^N r_{ij}x_{j,t}+\beta\sum_{j=1}^N r_{ij}(\hat{x}_{j,t}-x_{j,t})-\alpha_1(z_{i,t}-v_i\sum_{j=1}^N z_{j,t})-\alpha_1 v_i\sum_{j=1}^N z_{j,t}-x_{t}^*\notag\\
			&+\alpha_1 v_i\nabla f_t(x_t^*)\notag\\
			=&(1-\beta)x_{i,t}+\beta \sum_{j=1}^N r_{ij}x_{j,t}+\beta\sum_{j=1}^N r_{ij}(\hat{x}_{j,t}-x_{j,t})-\alpha_1 (z_{i,t}-v_i\sum_{j=1}^N z_{j,t})\notag\\
			&-\alpha_1 v_i(\alpha_2\sum_{j=1}^N (y_{j,t-1}-\hat{y}_{j,t-1})+\sum_{j=1}^N \nabla f_{j,t}(x_{j,t}))-x_{t}^*+\alpha_1 v_i\nabla f_t(x_t^*)\notag\\
			=&(1-\beta)x_{i,t}+\beta \sum_{j=1}^N r_{ij}x_{j,t}+\beta\sum_{j=1}^N r_{ij}(\hat{x}_{j,t}-x_{j,t})-\alpha_1 (z_{i,t}-v_i\sum_{j=1}^N z_{j,t})\notag\\
			&-\alpha_1 v_i\alpha_2\sum_{j=1}^N (y_{j,t-1}-\hat{y}_{j,t-1})-\alpha_1 v_i\sum_{j=1}^N (\nabla f_{j,t}(x_{j,t})-\nabla f_{j,t}(\overline{x}_t))-x_{t}^*-\alpha_1 v_i\nabla f_t(\overline{x}_t)\notag\\
			&+\alpha_1 v_i\nabla f_t(x_{i,t})-\alpha_1 v_i\nabla f_t(x_{i,t})+\alpha_1 v_i\nabla f_t(x_t^*)\notag\\
			=&(1-\beta)(x_{i,t}-\alpha_1 v_i\nabla f_t(x_{i,t})+\alpha_1 v_i\nabla f_t(x_t^*)-x_t^*)+\beta\sum_{j=1}^N r_{ij}(x_{j,t}-\alpha_1 v_i\nabla f_t(x_{j,t})\notag\\
			&+\alpha_1 v_i\nabla f_t(x_t^*)-x_t^*)+\beta\alpha_1 v_i\sum_{j=1}^N r_{ij}(\nabla f_t(x_{j,t})-\nabla f_t(x_{i,t}))+\beta\sum_{j=1}^N r_{ij}(\hat{x}_{j,t}-x_{j,t})\notag\\
			&-\alpha_1 (z_{i,t}-v_i\sum_{j=1}^N z_{j,t})-\alpha_1 v_i\alpha_2\sum_{j=1}^N (y_{j,t-1}-\hat{y}_{j,t-1})+\alpha_1 v_i\nabla f_t(x_{i,t})\notag\\
			&-\alpha_1 v_i\sum_{j=1}^N (\nabla f_{j,t}(x_{j,t})-\nabla f_{j,t}(\overline{x}_t))-\alpha_1 v_i\nabla f_t(\overline{x}_t),\label{lemma425}
		\end{align}
		%\vspace{-2em}
		from \cite{22}, we have $x_t^*=\mathcal{P}_\mathcal{X}(x_t^*-\alpha_1 u^Tv\nabla f_t(x_t^*))$. From the definition of 2-norm, Lemmas \ref{lemma51}, \ref{lemma31}, Assumption \ref{AS1}, and (\ref{lemma425}), we have
		\begin{align*}
			&\sum_{i=1}^N u_i\|x_{i,t+1}-x_{t+1}^*\|\notag\\
			\leq& \sum_{i=1}^N u_i\|x_{i,t+1}-x_{t}^*\|+\|x_{t+1}^*-x_t^*\|\notag\\
			=&\sum_{i=1}^N u_i\Bigg\|\mathcal{P}_\mathcal{X}\Bigg[(1-\beta)x_{i,t}+\beta\sum_{j=1}^N r_{ij}\hat{x}_{j,t}-\alpha_1 z_{i,t}\Bigg]-x_{t}^*\Bigg\|+\|x_{t+1}^*-x_t^*\|\notag\\
			\leq&\sum_{i=1}^N u_i\|(1-\beta)x_{i,t}+\beta \sum_{j=1}^N r_{ij}\hat{x}_{j,t}-\alpha_1 z_{i,t}-x_{t}^*+\alpha_1 v_i\nabla f_t(x_t^*)\|+\|x_{t+1}^*-x_t^*\|\notag\\
			\leq& (1-\beta)\sum_{i=1}^N u_i(1-\frac{3\alpha_1 v_i\mu}{4})\|x_{i,t}-x_t^*\|+\beta\sum_{i=1}^N u_i(1-\frac{3\alpha_1 v_i\mu}{4})\sum_{j=1}^N r_{ij}\|x_{j,t}-x_t^*\|\notag\\
			&+\beta\alpha_1\sum_{i=1}^N v_iu_iL(\sum_{j=1}^N r_{ij}\|x_{j,t}-\overline{x}_t\|+\|x_{i,t}-\overline{x}_t\|)+\beta\sum_{i=1}^N u_i\|\hat{x}_{i,t}-x_{i,t}\|\notag\\
			&+\alpha_1\sum_{i=1}^N u_i\|z_{i,t}-v_i\overline{z}_t\|+\alpha_1 u^Tv\alpha_2\sum_{j=1}^N \|y_{j,t-1}-\hat{y}_{j,t-1}\|+\alpha_1\sum_{j=1}^N Lu^Tv\|x_{j,t}-\overline{x}_t\|\notag\\
			&+\alpha_1\sum_{i=1}^N v_iu_iL\|x_{i,t}-\overline{x}_t\|+\|x_{t+1}^*-x_t^*\|\notag\\
			\leq& (1-\frac{3\alpha_1 l\mu}{4})\sum_{i=1}^N u_i\|x_{i,t}-x_t^*\|+(2L\beta+Lu^TvN+Lu^Tv)\alpha_1\|x_t-\textbf{1}\overline{x}_t\|+\beta\|x_t-\hat{x}_t\|\notag\\
			&+\alpha_1\|z_t-v\overline{z}_t\|+\alpha_1 u^Tv\alpha_2N\|y_{t-1}-\hat{y}_{t-1}\|+\|x_{t+1}^*-x_t^*\|.\label{lemma426}
		\end{align*}
		The proof is complete.
	\end{IEEEproof}

\end{document}